\documentclass[preprint, 10pt, nonatbib]{elsarticle}
\usepackage[utf8]{inputenc} 
\usepackage[english]{babel}

\usepackage[left=1.5cm, right=1.5cm, top=2cm, bottom=2cm]{geometry}
\usepackage{amsmath, amssymb}
\usepackage{mathtools}
\usepackage{url}
\usepackage{wrapfig}
\usepackage{subfiles}
\usepackage[squaren]{SIunits}
\usepackage{dcolumn}
\newcolumntype{d}[1]{D{.}{.}{#1}}
\usepackage{caption}
\usepackage[normalem]{ulem}
\usepackage{subcaption}
\usepackage{stfloats}
\usepackage{cuted}
\usepackage[section]{placeins}
\usepackage{lipsum}
\usepackage{todonotes}
\usepackage{float}
\usepackage{xcolor}
\usepackage{textcomp}

\definecolor{olympicred}{HTML}{EE334E}

\usepackage[colorlinks=true,   
            linkcolor=gray,    
            citecolor=olympicred,   
            urlcolor=gray]{hyperref}
\usepackage{orcidlink}
\usepackage[symbol]{footmisc}
\usepackage[T1]{fontenc}
\usepackage{xurl}

\usepackage{titlesec}

\renewcommand{\thesection}{\Roman{section}}

\titleformat{\section}
  {\normalfont\bfseries\centering\MakeUppercase} 
  {\thesection.} 
  {1em}         
  {}

\titlespacing*{\section}{0pt}{12pt plus 2pt minus 2pt}{4pt}

\usepackage[
    style=phys,
    citestyle=numeric-comp,
    bibstyle=numeric,
    maxnames=1,
    sorting=none
]{biblatex}

\DeclareSourcemap{
  \maps[datatype=bibtex]{
    \map{
      \step[fieldset=language, null]
    }
  }
}

\AtEveryBibitem{%
  \iffieldundef{doi}{}{\clearfield{url}}
  \clearfield{urldate}%
  \clearfield{language}%
  \clearfield{month}%
  \clearfield{day}%
}
\renewbibmacro*{urldate}{}  
\renewbibmacro*{language}{} 

\journal{}
\begin{document}
\begin{frontmatter}   
\selectlanguage{english}

\title{\textbf{Relative position calibration of the KM3NeT detectors with acoustic data\\ (The KM3NeT Collaboration) }}

\cortext[cor]{corresponding authors: \texttt{km3net-pc@km3net.de}; \texttt{lvoorend@km3net.de} (L.~Voorend); \texttt{mjg@nikhef.nl} (M.~de~Jong).}

\author[b,a]{O.~Adriani\,\orcidlink{0000-0002-3592-0654}}
\author[c,bi]{A.~Albert}
\author[d]{A.\,R.~Alhebsi\,\orcidlink{0009-0002-7320-7638}}
\author[d]{S.~Alshalloudi\,\orcidlink{0009-0000-6757-7224}}
\author[e]{F.~Ameli}
\author[f]{F.~Andersen\,\orcidlink{0009-0005-2153-3337}}
\author[g]{M.~Andre}
\author[h]{L.~Aphecetche\,\orcidlink{0000-0001-7662-3878}}
\author[i]{M. Ardid\,\orcidlink{0000-0002-3199-594X}}
\author[i]{S. Ardid\,\orcidlink{0000-0003-4821-6655}}
% ...
\address[a]{Universit{\`a} di Firenze, Dipartimento di Fisica e Astronomia, via Sansone 1, Sesto Fiorentino, 50019 Italy}
\address[b]{INFN, Sezione di Firenze, via Sansone 1, Sesto Fiorentino, 50019 Italy}
\address[c]{Universit{\'e}~de~Strasbourg,~CNRS,~IPHC~UMR~7178,~F-67000~Strasbourg,~France}
\address[d]{Khalifa University of Science and Technology, Department of Physics, PO Box 127788, Abu Dhabi,   United Arab Emirates}
\address[e]{INFN, Sezione di Roma, Piazzale Aldo Moro, 2 - c/o Dipartimento di Fisica, Edificio, G.Marconi, Roma, 00185 Italy}
\address[f]{IFIC - Instituto de F{\'\i}sica Corpuscular (CSIC - Universitat de Val{\`e}ncia), c/Catedr{\'a}tico Jos{\'e} Beltr{\'a}n, 2, 46980 Paterna, Valencia, Spain}
\address[g]{Universitat Polit{\`e}cnica de Catalunya, Laboratori d'Aplicacions Bioac{\'u}stiques, Centre Tecnol{\`o}gic de Vilanova i la Geltr{\'u}, Avda. Rambla Exposici{\'o}, s/n, Vilanova i la Geltr{\'u}, 08800 Spain}
\address[h]{Subatech, IMT Atlantique, IN2P3-CNRS, Nantes Universit{\'e}, 4 rue Alfred Kastler - La Chantrerie, Nantes, BP 20722 44307 France}
\address[i]{Universitat Polit{\`e}cnica de Val{\`e}ncia, Instituto de Investigaci{\'o}n para la Gesti{\'o}n Integrada de las Zonas Costeras, C/ Paranimf, 1, Gandia, 46730 Spain}
% ...
\address[bi]{Universit{\'e} de Haute Alsace, rue des Fr{\`e}res Lumi{\`e}re, 68093 Mulhouse Cedex, France}
% ...

\end{frontmatter}

\twocolumn[{%
  \begin{center}
  \begin{minipage}{0.8\textwidth}
    \begin{center}
      \large\textbf{ABSTRACT}
    \end{center}
    \small
    The KM3NeT water Cherenkov neutrino detectors ORCA and ARCA, located at the bottom of the Mediterranean Sea, consist of vertical detection units anchored to the seabed. Together these units support thousands of optical modules. Nanosecond precision on the photon arrival times is required to accurately reconstruct the direction of neutrino events. Since the flexible detection units move under the influence of the sea currents, the relative position of the optical modules must be continually calibrated. This is achieved using a network of acoustic emitters and receivers and a mechanical model that parameterises the characteristic shape of the detection units under the influence of the sea currents. For representative partial configurations of the ORCA and ARCA detectors, acoustic time residuals show good agreement between the fitted detector geometry and measured signal arrival times, with Gaussian widths of $34.0\,\rm{\micro s}$ and $49.5\,\rm{\micro s}$, corresponding to path lengths of approximately $5.1\,\rm{cm}$ and $7.4\,\rm{cm}$ for ORCA and ARCA, respectively. Consecutive fits at a 10-minute interval show small and smooth variations in tilt angles of the detection units over time, confirming that the calibration cadence, combined with linear interpolation, is sufficient to track the movement of the optical modules. The results demonstrate that the system meets the relative positioning accuracy of $20\,\rm{cm}$ required for neutrino reconstruction in KM3NeT.
  \end{minipage}
  \end{center}
  \vspace{1em}
}]

\setcounter{section}{0} 
\setcounter{equation}{0} 

\section{Introduction}
The KM3NeT research infrastructure in the Mediterranean Sea comprises two neutrino detectors \cite{adrian-martinez_letter_2016}. The ORCA detector is located off the coast of Toulon, France, at a depth of approximately $2450\,\rm{m}$. Its configuration is optimised for the study of neutrino oscillations and the determination of the neutrino mass ordering using atmospheric neutrinos. The ARCA detector is located offshore Portopalo di Capo Passero, Sicily, Italy, at a depth of about $3500\,\rm{m}$. Its configuration is optimised for the study of astrophysical neutrino sources. Both detectors are still under construction but are already operating in partial configurations.

Neutrinos are detected through the Cherenkov radiation produced by relativistic charged particles emerging from neutrino interactions. The Cherenkov photons are collected with photomultiplier tubes (PMTs) distributed over a large volume of seawater. A set of 31 PMTs together with electronic boards are housed in a pressure-resistant glass sphere, called a digital optical module (DOM) \cite{aiello_km3net_2022}. A group of eighteen DOMs, interconnected by an electro-optical cable, are attached to two vertical ropes which are connected to a T-bar at an anchor. The electro-optical cable is connected to a base module at the anchor. A buoy is attached at the top of the two ropes. The combination of anchor, ropes, DOMs, cables and buoy is referred to as a detection unit (DU) \cite{aiello_deep-sea_2020}. Via the base module and a network of electro-optical cables at the seafloor, all the data collected by the DOMs are transmitted to a control station at the shore. In ORCA, groups of four DUs are connected in a daisy chain to a hub, the node. In ARCA, up to fourteen DUs are deployed in a star configuration connected to a central hub, the junction box. The horizontal spacing between DUs and the vertical spacing of DOMs on a DU have been optimised for the science goals of ORCA and ARCA. The horizontal DU spacing is on average $20\,\rm{m}$ and $90\,\rm{m}$ and the vertical DOM spacing is on average $9\,\rm{m}$ and $36\,\rm{m}$ for ORCA and ARCA, respectively. In ORCA, a separate calibration base is also deployed, which is equipped with additional calibration hardware. An instrumentation unit is connected to the calibration base, hosting sensors to measure various water properties \cite{le_breton_calibration_2021}.

The reconstruction of the arrival direction of a neutrino relies on time correlations of the detected photons with nanosecond precision. Therefore, precise knowledge of the distance between DOMs is required. These distances change since the DUs sway as an effect of sea currents. The distances between detector elements are determined using an acoustic calibration system. Acoustic signals from emitters placed on the seabed are recorded by receivers in the DOMs and on the DU anchors. The shape of a DU under the influence of sea currents is parameterised by a mechanical model in which the hydrodynamic drag and buoyancy of its components are taken into account. As a result, a limited set of parameters per DU is used to describe the positions of all its DOMs. These parameters are determined by a simultaneous fit to the measured arrival times of the acoustic events from all emitters. The positions of acoustic beacons and anchors after deployment are determined using a static position fit procedure. During data taking, the movement of the DOMs due to sea currents is continually monitored with a dynamic position fit. Together, these two procedures yield the relative position calibration, which forms one component of the complete KM3NeT calibration chain. Complementary calibration procedures for the absolute detector orientation, DOM orientation, timing offset, and PMT response are also applied.

A description of the acoustic calibration system of ORCA and ARCA is given in section \ref{sec: acoustic_system}, including the specifications of the beacons and receivers, data recording and acoustic event triggering. Sound velocity models are introduced in section \ref{sec: sound_velocity}. The mechanical model describing the buoyancy and drag of the DUs and their movement due to sea currents is defined in section \ref{sec: mechanical_model}. The parametrisation of the detector geometry in static and dynamic parameters is presented in section \ref{sec: detector_parameters}. The KM3NeT position calibration fit procedure is explained in section \ref{sec: fit} followed by an evaluation of its performance in section \ref{sec: performance}. While such evaluation is presented for representative data taking periods of both ORCA and ARCA, the relative position calibration procedure presented in this article has been applied to all data collected since 2020 and is used in recent data analyses \cite{aiello_measurement_2024, aiello_observation_2025}.

\section{Acoustic calibration system}\label{sec: acoustic_system}
In both ORCA and ARCA, acoustic beacons are placed on a selection of anchors of detection units as well as recoverable structures outside the detector footprint. In ORCA, an additional acoustic beacon is placed on the calibration base. In ARCA, additional acoustic beacons are placed on the junction boxes and on the Marine Hazard platform \cite{scappuzzo_improved_2022}. The acoustic beacons placed on the recoverable structures are battery-powered, while all other acoustic beacons are connected to the KM3NeT power system. The acoustic beacons are equipped with FFR-SX30 transducers manufactured by Sensor Technology Ltd.\ and operate in the $20$--$50\,\rm{kHz}$ frequency range \cite{sensor_technology_ltd_ffr-sx30_nodate}. They provide the emission of short intense signals with a sound level of approximately $180\,\rm{dB}$ re $1\,\rm{\micro Pa/V}$ at $1\,\rm{m}$ at $34\,\rm{kHz}$ \cite{viola_characterisation_2016}. Sound levels vary slightly depending on the selected intensity level and emission frequency. A custom electronic board enables communication with the transducer and controls the emission of the signal \cite{llorens_sound_2012}. Each acoustic beacon is pre-programmed to emit an acoustic pulse with a characteristic waveform, amplitude and repetition rate. A bidirectional RS232 link to the base module on the anchor allows for reconfiguration and optimisation of the signal characteristics for acoustic emitters connected to the KM3NeT power system. Their acoustic emission can be activated through an external electric trigger signal.

The acoustic signals are detected by two types of sensors: a piezoelectric sensor (referred to as \textit{piezo}), glued to the inside of the glass sphere at the bottom of each DOM, and a hydrophone, placed on a corner of the anchor of a selection of DUs and the calibration base \cite{aiello_km3net_2022,viola_acoustic_2016}. The piezos are designed with a sensitivity of $-160\,\rm{dB}$ re $1\,\rm{V/\micro Pa}$ at $50\,\rm{kHz}$, with a $\pm3\,\rm{dB}$ variation in the range $10$--$70\,\rm{kHz}$. The DG1330 hydrophones designed by co.l.mar.\ are used \cite{colmar_italia_digital_2019}. They operate in a wide frequency range from $5\,\rm{Hz}$ to $90\,\rm{kHz}$. They are omnidirectional and have two output channels, with sensitivities of $-156\,\rm{dB}$ re $1\,\rm{V/\micro Pa}$ at $5\,\rm{kHz}$ and $-176\,\rm{dB}$ re $1\,\rm{V/\micro  Pa}$ at $5\,\rm{kHz}$.

Each acoustic beacon emits a unique waveform as a sweep signal, varying its frequency over time in a specific range. The sweep spans a $2$--$9\,\rm{kHz}$ range and has a duration of $5\,\rm{ms}$. Battery-powered beacons are optimised for low energy consumption and are configured to emit a series of $10$--$12$ signals over approximately one minute, every $10$ minutes, with a repetition interval of a few seconds between consecutive signals. Beacons connected to the power system emit signals at regular intervals, with a single emission typically every $30$--$60\,\rm{s}$. In the case of piezos, the received analogue signals are digitised by an electronic board in the DOM, while in the case of hydrophones this is done by electronics inside the hydrophone itself. The received acoustic signals are timestamped using the detector master clock provided by the central-logic board, at a sampling frequency of $195.3125\,\rm{kHz}$ ($25\,\rm{MHz}/2^{8_{bits} - 1}$)\cite{aiello_km3net_2019}. A $24$-bit amplitude quantisation is used. Data are formatted according to the AES3 standard. User Data Protocol (UDP) is used to transmit the data to the control station on shore through optical fibre. Here, an acoustic data filter is applied to the data stream. The acoustic data filter uses a matched filter algorithm which cross-correlates the raw data with the signal waveform templates to recover the signal time of arrival. The accuracy of the acoustic data filter is limited by the frequency range of the sweep signal and the data sampling frequency. Together with the intrinsic response characteristics of the hardware, this results in an estimated uncertainty on the individual times of arrival of about $50\,\rm{\micro s}$. In addition to the time of arrival, the acoustic data filter also records the receiver identifier and a quality factor, equivalent to the cross-correlation maximum. Subsequently, an acoustic event builder triggers acoustic events. The trigger of an event is based on a coincidence of estimated times of emission from a given emitter using a static detector description. If the number of times of emission in a predefined time-window exceeds a preset minimum, an acoustic event is triggered and stored. An acoustic event contains an ensemble of times of arrival as well as associated receiver and emitter identifiers. The acoustic events serve as the input for the position fit described in section \ref{sec: fit}.
\section{Sound velocity}\label{sec: sound_velocity}
To use the acoustic system for the position calibration of the detector, precise knowledge of the speed of sound $c$ in the deep-sea water is required. Several measurements have been conducted at both the ORCA and ARCA sites using a SeaBird Conductivity-Temperature-Depth (CTD) probe \cite{sea-bird_scientific_sbe_nodate-1, sea-bird_scientific_sbe_nodate}. The sound velocity is measured indirectly through measurements of the salinity, temperature and pressure. Their relation with the sound velocity is described by the Chen-Millero equation (UNESCO equation) \cite{chen_speed_1977, fofonoff_n_algorithms_1983, wong_speed_1995}. The resulting absolute sound velocity accuracy is better than $0.5\,\rm{m/s}$, while the relative accuracy is around $0.05\,\rm{m/s}$ \cite{sea-bird_electronics_inc_determination_nodate}. A sound velocity profile as a function of depth $D$ is created in both ORCA and ARCA using the depth-pressure relationship described by Leroy and Parthiot \cite{leroy_depth-pressure_1998}. The calculated sound velocities from the CTD measurements are in agreement with direct measurements of the sound velocity using the Valeport miniSVS sensor present on the ORCA instrumentation unit \cite{valeport_limited_minisvs_2024}.

In the deep waters of the Mediterranean Sea, no significant seasonal variations in the sound velocity have been observed \cite{lahmann_ultra-high-energy_2011}. From the measurements at both sites, it was found that the speed of sound $c(D)$ follows an approximate linear dependence with depth. It can therefore be parameterised as Equation \ref{eq: speed_of_sound}.
\begin{equation}\label{eq: speed_of_sound}
    c(D) = \frac{dc}{dD}(D-D_0)+c_0
\end{equation}
Here, the depth $D$ is defined to be $0\,\rm{m}$ at the water surface, and negative below the surface. The values of the slope, $dc/dD$, the reference depth, $D_0$, and reference speed, $c_0$, for both ORCA and ARCA are presented in Table \ref{tab: speed_of_sound}. These parameterisations are used to cover the depth range of the detectors, from approximately $2250$--$2450\,\rm{m}$ and $2800$--$3500\,\rm{m}$ in ORCA and ARCA, respectively. The difference in $c_0$ arises from the different temperature and salinity at the two sites.
\begin{table}[H]
    \centering
    \begin{tabular}{cccc}
        Detector & $dc/dD\,\rm{[s^{-1}]}$ & $D_0\,\rm{[m]}$ & $c_0\,\rm{[m/s]}$\\
        \hline
        \\[-2ex] 
        ORCA & $-0.017$ & $-2000$ & $1538$ \\
        ARCA & $-0.017$ & $-2000$ & $1541$
    \end{tabular}
    \caption{Parameterisation values for the speed of sound $c$ measured at the ORCA and ARCA sites following Equation \ref{eq: speed_of_sound}.}
    \label{tab: speed_of_sound}
\end{table}

\section{Mechanical model}\label{sec: mechanical_model}
The mechanical model describes the shape of the KM3NeT detection units, which is curved with respect to the vertical due to sea currents. It takes into account both the buoyancy and hydrodynamic drag of the DUs. The slender design of the DUs is optimised for sufficient buoyancy in the seawater to keep the unit taut while minimising drag as much as possible. The $432\,\rm{mm}$ diameter DOMs provide about $+0.12\,\rm{kN}$ buoyancy. They are connected to a pair of parallel $4\,\rm{mm}$ diameter, $12\,\rm{kN}$ strength, Dyneema\textsuperscript{\textregistered} DM20 ropes with a titanium collar \cite{aiello_deep-sea_2020}. These neutrally buoyant Dyneema\textsuperscript{\textregistered} ropes have been specified for minimal creep and are pre-stretched at $2.5\,\rm{kN}$ before deployment. Along the ropes, a vertical electro-optical cable is attached: a $7\,\rm{mm}$ diameter oil-filled polyethylene tube guiding optical fibres and copper wires for data and power transport from and to the DOMs. This cable is also neutrally buoyant. At the top of the DU, the Dyneema\textsuperscript{\textregistered} ropes are attached to a cylindrical syntactic foam buoy made from hollow glass beads in two-component resin. The shape of the buoy is the same for ORCA and ARCA, with a diameter of $420\,\rm{mm}$ and height of $1700\,\rm{mm}$. However, their application at different depths requires distinct amounts of resin, resulting in a buoyancy of roughly $+1.25\,\rm{kN}$ and $+1.1\,\rm{kN}$ in ORCA and ARCA, respectively. The overall buoyancy of the vertical structure of a KM3NeT DU is approximately $+3.5\,\rm{kN}$. 

The drag force $\vec{F}_i$ experienced by element $i$ of the DU can be expressed as a function of the sea current velocity $\vec{v}_i$ at the element, the seawater density $\rho$, the drag coefficient $C_i$ and the area $A_i$ perpendicular to the sea current velocity, as given in Equation \ref{eq:drag}.
\begin{equation}
  \vec{F}_i = \frac{1}{2}\,\rho\, C_i\, A_i\, \left|\vec{v}_i\right|\,\vec{v}_i = f_i\, \left|\vec{v}_i\right|\,\vec{v}_i 
  \label{eq:drag}
\end{equation}
This expression is simplified by assuming cylindrical symmetry of the DU, so that the drag coefficient and the area can be evaluated for a sea current perpendicular to the plane of the two Dyneema\textsuperscript{\textregistered} ropes. The seawater density $\rho$, the drag coefficient $C_i$ and the area $A_i$ can then be combined into the single proportionality constant $f_i \equiv \tfrac{1}{2}\rho\, C_i A_i$.

The net buoyancy force $W_i$ on element $i$ can be expressed as a function of its mass $m_i$, its volume $V_i$, $\rho$ and the gravitational acceleration $g$ as defined in Equation \ref{eq: buoyancy}. 
\begin{equation}\label{eq: buoyancy}
    W_i = \rho\,V_i\,g - m_i\,g
\end{equation}
The buoyancy force acts opposite to gravity on the detector elements. The positions of the elements on the DU are constrained through tension in the Dyneema\textsuperscript{\textregistered} ropes. Using the simplification that the sea current velocity $v$ is uniform along the DU, the total drag force $F(s) \equiv f(s)\,v^2$ and buoyancy force $W(s)$ at arc length $s$ along the DU are the cumulative sums of the forces on all elements above $s$. The arc length $s$ is defined to be $0$ at the T-bar of the anchor and increases along the shape of the DU.

When the sea current direction is horizontal and constant along the length of the DU, the DU tilts in that same direction. The shape of the DU driven by such sea currents can be described by the tilt angle $\theta(s)$ at arc length $s$ along the DU, which is defined by the ratio of the drag and buoyancy force following Equation \ref{eq: theta}. 
\begin{equation}\label{eq: theta}
    \tan\left(\theta(s)\right) = \frac{F(s)}{W(s)} = \frac{f(s)\,}{W(s)}\,v^2
\end{equation}
Using the small angle approximation for the DU tilt, relating the vertical displacement $\Delta z$ of a DOM to its change in arc length $\Delta s$ along the DU with $\Delta z \approx \Delta s$, the horizontal displacement from the anchor $r(s_j)$ of a DOM at arc length $s_j$ along the DU can be written as in Equation \ref{eq: displacement}.
\begin{equation}\label{eq: displacement}
    r(s_j) \approx v^2\,\left[\sum_{i=1}^{j}\frac{f(s_i)}{W(s_i)}(s_i-s_{i-1})\right] \equiv v^2\,M(s_j)
\end{equation}
The horizontal displacement of a DOM is the sum of the horizontal displacements of all DOMs up to the DOM at arc length $s_j$. 

\begin{figure}[H]
    \centering
    \includegraphics[width=\linewidth]{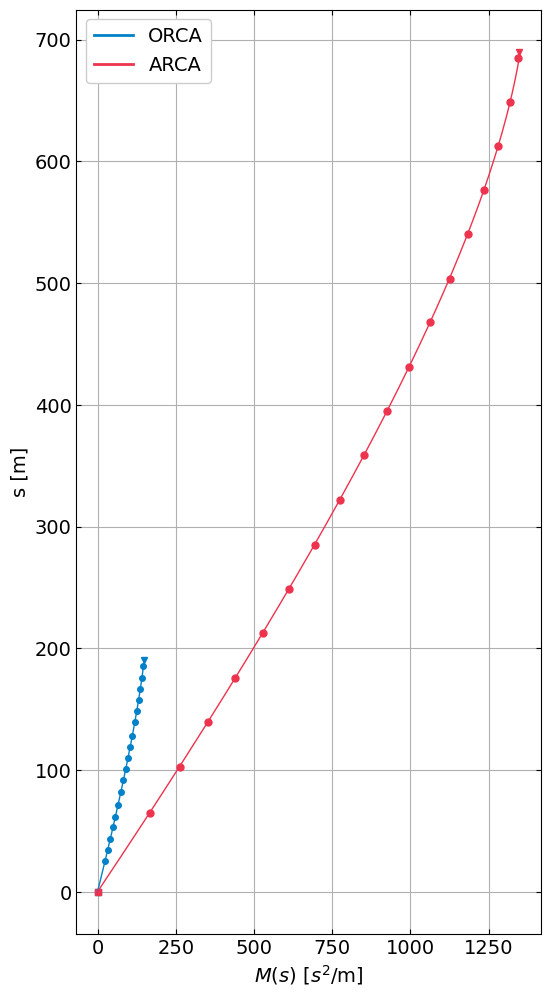}
    \caption{Mechanical model $M(s)$ of the KM3NeT ORCA and ARCA DUs. Points show the mechanical model values of detector elements based on their buoyancy and drag following Equation \ref{eq: displacement}. On both lines, the bottom square represents the T-bar of the anchor, the top triangle the buoy and the eighteen circles in between represent the DOMs. Solid lines present the analytical description of the DU shapes using Equation \ref{eq: mechanical_model_fit}.}
    \label{fig: mechanical_model}
\end{figure}

The part in brackets of Equation \ref{eq: displacement} is defined as the mechanical model $M(s)$. Using the information about the drag and buoyancy of all DU components in ORCA and ARCA, the mechanical model can be analytically described with three parameters, following Equation \ref{eq: mechanical_model_fit}. 
\begin{equation}\label{eq: mechanical_model_fit}
    M(s) = \gamma \left[s + \beta\,\ln(1-\alpha s)\right]
\end{equation}
The mechanical model and its analytical description can be seen in Figure \ref{fig: mechanical_model}. Following Equation \ref{eq: mechanical_model_fit}, the shape of the DUs can be fully parametrised by the mechanical model constants $\alpha$ and $\beta$. The scaling constant $\gamma$ can be absorbed into the unknown sea current velocity $v$ in Equation \ref{eq: displacement}. The mechanical model constants for the ORCA and ARCA detection units are presented in Table \ref{tab: mechanical_model}. 
\begin{table}[H]
    \centering
    \begin{tabular}{l d{1.5} d{3.3}}
        Detector & \multicolumn{1}{c}{$\alpha\,\mathrm{[m^{-1}]}$} & \multicolumn{1}{c}{$\beta\,\mathrm{[m]}$} \\
        \hline
        \\[-2ex] 
        ORCA & 0.00311 & 85.966\\
        ARCA & 0.00096 & 290.628
    \end{tabular}
    \caption{Mechanical model constants $\alpha$ and $\beta$ used to describe the shape of the KM3NeT ORCA and ARCA DUs driven by homogeneous sea currents, following Equation \ref{eq: mechanical_model_fit}.}
    \label{tab: mechanical_model}
\end{table}
\vspace*{-3mm}

\section{Parameterisation of the detector geometry}\label{sec: detector_parameters}
The detector geometry is parameterised by a set of \textit{static} and \textit{dynamic} parameters that define the positions of all detector elements at any time. The static parameters are determined first, followed by the dynamic parameters. The static parameters are constant for the detector configuration and include the following elements:
\begin{itemize}
    \item \textit{Acoustic beacons:} the $xyz$-positions of the emitters placed on the calibration base, junction boxes and recoverable structures.
    \item \textit{Detection Units:} the $xyz$-positions of the top of the T-bar on the anchor of each of the DUs.
    \item \textit{Anchors:} the orientation $R$ of the anchor, determining the relative position of both the acoustic beacon and the hydrophone with respect to the top of the T-bar.
    \item \textit{DOMs:} the arc length $s$ of each DOM along its DU, measured from the top of the T-bar.
\end{itemize}
The dynamic parameters change as a function of time and comprise:
\begin{itemize}
    \item \textit{Detection Units:} the tilt angles $T_x$ and $T_y$, the second order correction terms to the tilt angles $T_{x2}$ and $T_{y2}$ and the stretching factor $\epsilon$ of the Dyneema\textsuperscript{\textregistered} ropes for each of the DUs. In this, $x$ and $y$ refer to the direction of the tilt. 
\end{itemize}
The tilt angles $T_x,T_y$ are defined as the angles of the DU at the top of the T-bar with respect to the vertical and relate to the effective height $z'$ in $x$ and $y$ following Equations \ref{eq: effective_height}--\ref{eq: effective_tilt_y}.
\begin{equation}\label{eq: effective_height}
    z'(s) \equiv s + \beta\,\ln(1-\alpha s)
\end{equation}
\begin{equation}\label{eq: effective_tilt_x}
    d x \equiv T_x\, d z'  
\end{equation}
\begin{equation}\label{eq: effective_tilt_y}
    d y \equiv T_y\,d z' 
\end{equation}
The definition of the effective height in Equation \ref{eq: effective_height} follows from the mechanical model in Equation \ref{eq: mechanical_model_fit}. The tilt angles are used to parameterise the direction and tilt amplitude of each of the DUs driven by the sea current. The parameters $T_{x2}$ and $T_{y2}$ are used in addition as second order correction terms to the horizontal displacement. They become important during periods of quickly varying sea currents, driving DU movements from the top down and can accommodate the effects of stratification of the sea current. As a result, the limitations due to the assumptions of mechanical equilibrium and constant sea currents from the mechanical model are mitigated. The stretching factor $\epsilon$ is used to describe the creep of the Dyneema\textsuperscript{\textregistered} ropes as a function of time. This effect is most prominent in the first months after deployment of the DUs.

\section{Calibration procedure}\label{sec: fit}
The acoustic position calibration determines all static and dynamic detector parameters by minimising the residuals between the measured and the expected times of arrival for acoustic events. Thanks to the detector parameterisation, the number of free parameters is reduced from $54$ to $5$ per DU, considering the 3D-position of every optical module has to be determined. This reduces computational costs by roughly two orders of magnitude and accounts for correlations between parameters, allowing for a simultaneous global fit of all parameters.

The expected time of arrival $\hat{t}_A[l,k]$ of an acoustic signal at DOM $k$ of DU $l$ can be calculated with Equation \ref{eq: ToA}.
\begin{equation}\label{eq: ToA}
    \hat{t}_A[l,k] = t_E + \frac{|\bar{x}_0[l] + \Delta \bar{x}[l,k] - \bar{x}_E|}{\left<c\right>}
\end{equation}
Here, $t_E$ is the time of emission of the signal. Since many of the acoustic signals originate from autonomous acoustic beacons, their time of emission is unknown \textit{a priori}. The parameter $t_E$ is determined together with the parameters of the detection units in the global fit. In Equation \ref{eq: ToA}, $\bar{x}_0[l]$ is the T-bar position of DU $l$, $\Delta \bar{x}[l,k]$ is the distance from the T-bar to DOM $k$, $\bar{x}_E$ is the position of the emitter and $\left<c\right>$ is the average speed of sound between the emitter and the receiver using Equation \ref{eq: speed_of_sound} with the values in Table \ref{tab: speed_of_sound}. 

Assuming that $T_x \ll 1$, $T_y\ll1$, the arc length $s[l,k]$ along the DU as a function of the true $z[l,k]$ position of the DOM can be expressed by Equation \ref{eq: true_height}.
\begin{equation}\label{eq: true_height}
\begin{split}
    s[l,k] ={}& z[l,k]\;\sqrt{1+T_x^2+T_y^2} + \beta\,\left(T_x^2+T_y^2\right)\,\ln\left(1-\alpha\, z[l,k]\right)\, \\ &+ \frac{1}{2}\left(T_x^2+T_y^2\right)\;\alpha \beta^2\left(\frac{1}{1-\alpha\, z[l,k]}-1\right)
\end{split}   
\end{equation}
Taking into account the dynamic stretching $\epsilon[l]$, the transformed arc length $s'[l,k]$ of DOM $k$ along DU $l$ is given by Equation \ref{eq: transformed_arc_length}.
\begin{equation}\label{eq: transformed_arc_length}
    s'[l,k] = \left(1+\epsilon[l]\right)s[l,k] 
\end{equation}
Combining equations \ref{eq: true_height} and \ref{eq: transformed_arc_length} with the second order tilt corrections, the components of $\Delta\bar{x}[l,k]$ are written as a function of the dynamic detector parameters in Equations \ref{eq: delta_x}--\ref{eq: delta_z}.
\begin{align}
    \Delta x[l,k] &= T_x[l]\;z'(s'[l,k]) + T_{x2}[l]\,s^2[l,k]\label{eq: delta_x} \\
    \Delta y[l,k] &= T_y[l]\;z'(s'[l,k]) + T_{y2}[l]\,s^2[l,k]\label{eq: delta_y} \\
    \Delta z[l,k] &= f^{-1}\big(s'[l,k]\big)\label{eq: delta_z}
\end{align}
Here, $f^{-1}$ is the inverse of Equation \ref{eq: true_height} with respect to $z[l,k]$, which is numerically approximated through an iterative procedure.

The internal KM3NeT software framework Jpp (C\texttt{++}) is used for the acoustic position calibration. It uses robust regression to minimise the weighted $\chi^2$ in Equation \ref{eq: chi2}.
\begin{equation}\label{eq: chi2}
    \chi^2 = \omega^2 \cdot \varphi\left(\frac{t_A - \hat{t}_A}{\sigma}\right)
\end{equation}
Here, $\omega^2$ is the hit weight, scaling the contribution of an acoustic beacon to the total number of pings, $\varphi$ is an M-estimator of choice, $t_{A}$ is the measured time of arrival, $\hat{t}_{A}$ is the predicted time of arrival and $\sigma$ is the assumed uncertainty on the measured time of arrival. A Lorentzian M-estimator as in Equation \ref{eq: lorentzian} is used, with the option to use a linear or Gaussian form to improve convergence. 
\begin{equation}\label{eq: lorentzian}
    \varphi_{\rm{Lor}}(u) = \ln\!\left(1 + \tfrac{1}{2}u^2\right)
\end{equation}
The estimated uncertainty of $\sigma = 50\,\rm{\micro s}$ from section \ref{sec: acoustic_system} is assumed for all measured times of arrival. 

The $\chi^2$ is evaluated on an acoustic data set covering 10 minutes of detector operation time, assuring inclusion of all emitter sequences. Assuming each acoustic pulse emitted is recorded in all 18 piezos and the hydrophone on a DU, the number of datapoints $n_p$ used for a single $\chi^2$ evaluation is given by Equation \ref{eq: n_datapoints}.
\begin{equation}\label{eq: n_datapoints}
    n_p = 19N\cdot\sum_{i=1}^M n_i
\end{equation}
Here $M$ is the number of emitters, $n_i$ the number of pings per sequence for emitter $i$ and $N$ the number of DUs. 

After deployment of new DUs or acoustic beacons, first a \textit{static position calibration} is conducted. This step determines the relative positions of the newly deployed elements with respect to the already existing detector elements, by optimisation of the static parameters of those new elements. The starting configuration is built from a combination of the previous calibrated detector geometry and the positions of new elements measured during the sea operation. The static position calibration typically uses 24 hours of acoustic data to avoid biases from detector movement and to assure a large redundancy in datapoints for the optimisation of the large number of static parameters. The static calibration minimises the mean $\chi^2$ (as defined in Equation \ref{eq: chi2}) for all 10-minute time windows in this period. In this way, the static parameters are optimised independent of the swaying of the DUs. In a sequence of stages, subsets of the static parameters are optimised, with increasing precision at each stage. The sequence of stages differs between the various detector configurations, but the static calibration typically begins with optimising the beacon positions, continues by determining the DU anchor positions, and finishes with resolving the arc lengths of the individual DOMs along each DU. The optimisation comprises a conjugate gradient descent minimisation of the mean $\chi^2$. This determination of the static parameters does not constrain the absolute orientation of the detector. For this, independent measurements of the absolute positions of sufficient detector elements are required, serving as reference for the other detector elements during the static calibration. Alternatively, measurements of the bathymetry or the cosmic ray Moon and Sun shadows could be used for this purpose \cite{aiello_first_2023}.

The detector geometry as derived from the static calibration serves as the underlying geometry for the \textit{dynamic position calibration}. This step of the calibration aims at the determination of the positions of the DOMs subject to sea currents as a function of time, by fitting and storing the dynamic parameters. The dynamic position calibration optimises these parameters for every 10-minute interval of detector operation time through minimisation of the $\chi^2$ (Equation \ref{eq: chi2}), while keeping the static parameters fixed. The time intervals are treated independently and no continuity conditions are enforced. For the reconstruction of physics events, a linear interpolation of the fit parameters between consecutive dynamic calibration time windows is used to determine the best estimation for the locations of the DOMs at the time of the detection of the event.

The number of free parameters $n_f$ in each fit is given by Equation \ref{eq: free_parameters}. 
\begin{equation}\label{eq: free_parameters}
    n_f = \sum_{i=1}^{M}n_i+5N\
\end{equation}
Here, $M$ is the number of emitters, $n_i$ is the number of pings per sequence, $5$ is the number of dynamic parameters per DU as introduced in section \ref{sec: detector_parameters} and $N$ is the number of DUs. Comparing $n_f$ to the number of datapoints $n_p$ from Equation \ref{eq: n_datapoints}, it can be seen that the number of degrees of freedom grows with the detector size. Therefore, a bigger detector results in smaller statistical uncertainties for the dynamic position calibration. To minimise the $\chi^2$, a custom Levenberg-Marquardt algorithm for nonlinear least-squares fitting is implemented. Since the number of datapoints $n_p$ is much larger than the number of free parameters $n_f$, the computational cost of this minimisation is dominated by the construction of the Hessian matrix. However, each measured time of arrival involves only six free parameters (one time of emission and the five dynamic parameters of one DU). The custom implementation exploits the sparsity of the Hessian matrix, reducing the computational cost by a factor of $(6/n_f)^2$.

\section{Performance}\label{sec: performance}
Considering the speed of light in water, achieving the target time resolution for photon detection of about $1\,\rm{ns}$ requires knowledge of the relative positions of the DOMs with an accuracy of $20\,\rm{cm}$ \cite{bagley_p_km3net_2010}. For the size and shape of the DUs in ORCA and ARCA, this converts to an accuracy on the tilt angles of approximately $1\,\rm{mrad}$ and $0.5\,\rm{mrad}$, respectively. Such an accuracy on the tilt angles is likewise necessary to achieve the corresponding target angular resolution.

\begin{figure}[H]
    \centering
    \begin{subfigure}{\linewidth}
        \centering
        \includegraphics[width=\linewidth]{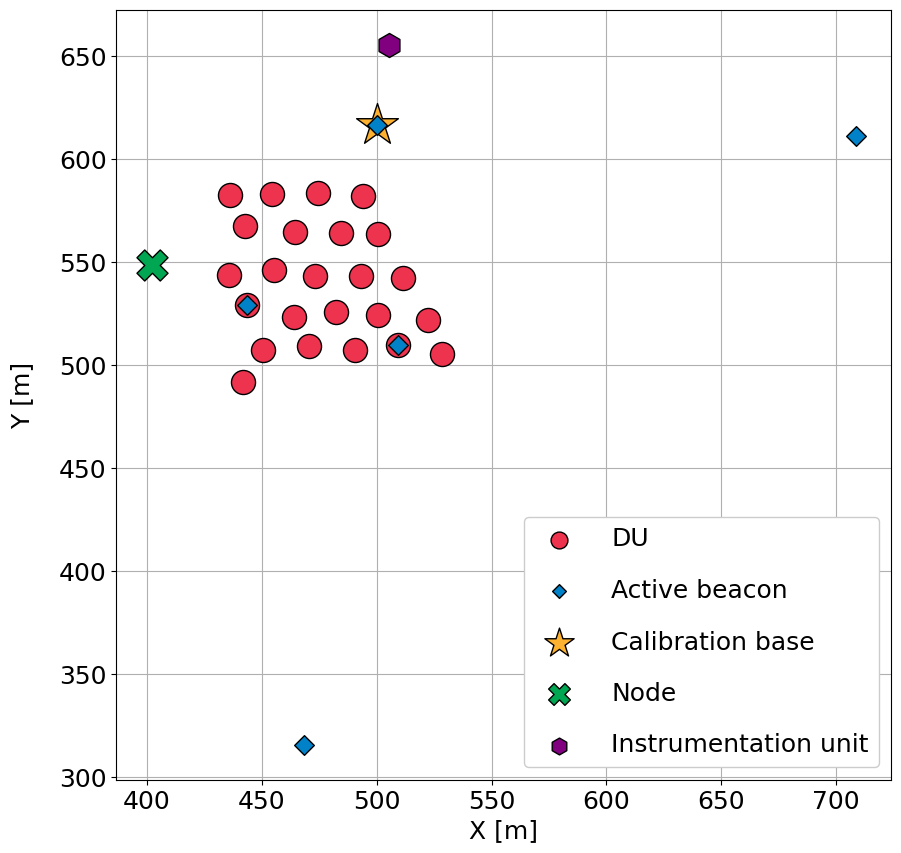}
        \caption{ORCA24}
        \label{fig: footprint_ORCA}
    \end{subfigure}

    \vspace{1em}
    
    \begin{subfigure}{\linewidth}
        \centering
        \includegraphics[width=\linewidth]{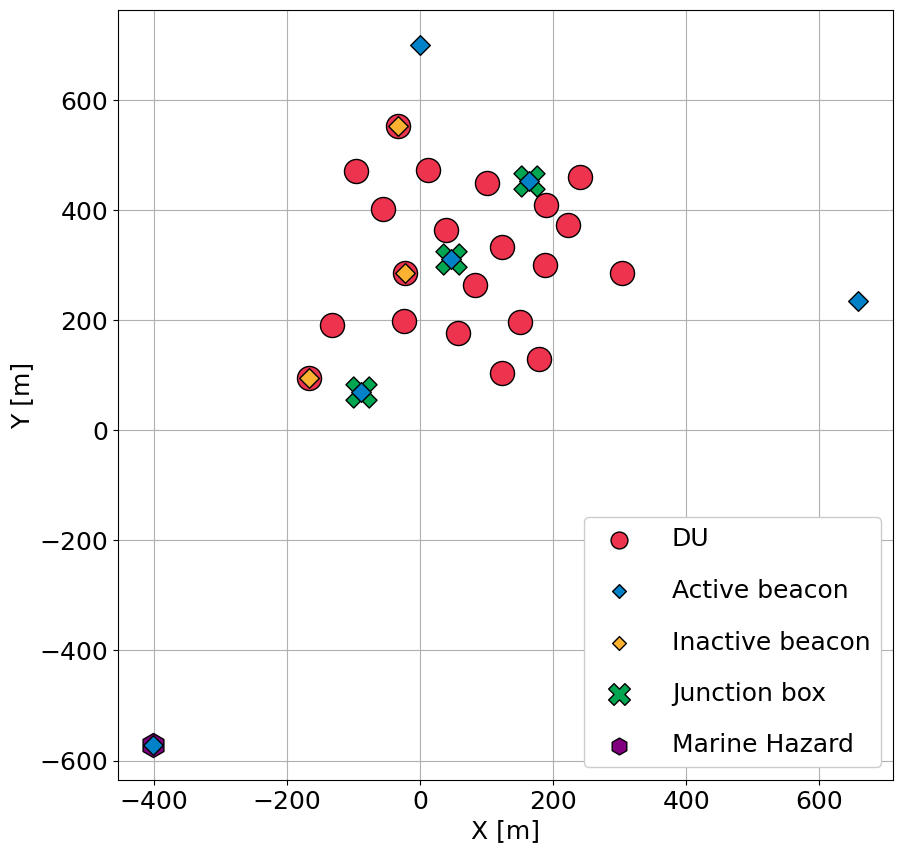}
        \caption{ARCA21}
        \label{fig: footprint_ARCA}
    \end{subfigure}
\caption{Footprint of the ORCA24 (a) and ARCA21 (b) detector configurations, indicating the locations of the various detector elements in the respective coordinate systems of the detectors. The coordinate systems are defined relative to the WGS84 UTM coordinates $``32\rm{N}\,256500\,4743000"$ and $``33\rm{N}\,587600 \,4016800"$ for ORCA and ARCA, respectively.}
\label{fig: footprints} 
\end{figure}

The performance of the acoustic position calibration is discussed for the ORCA24 and ARCA21 detectors. These detector configurations have a rather long operation time and therefore lend themselves well for a study of the position calibration for an extended period of time. The ORCA24 detector took data for $249$ days in the period from 05/03/2025 to 12/12/2025. The ARCA21 detector took data for $308$ days in the period from 22/09/2022 to 11/09/2023. The configuration of the ORCA24 and ARCA21 detector is shown in Figures \ref{fig: footprint_ORCA} and \ref{fig: footprint_ARCA}, respectively. The ORCA24 configuration consists of 24 DUs, three autonomous acoustic beacons placed outside the detector footprint and an acoustic beacon placed on two of the anchors. The autonomous beacon to the South of the detector turned off on 16/05/2025. The ARCA21 configuration consists of 21 DUs, three autonomous acoustic beacons outside the detector footprint, three junction box beacons placed inside the detector footprint and an acoustic beacon placed on three of the anchors. The beacons on the anchors were turned off for operation purposes for the full data taking period. The junction box beacons were switched off from 24/01/2023 until 08/02/2023 and from 15/03/2023 until 20/03/2023. For this analysis, only acoustic signals from the piezo sensors inside the DOMs were used. 

The static position calibration followed by the dynamic position calibration were performed on AMD EPYC 7453 processors for both detectors. The stability of the static position calibration was verified for different 24-hour data-taking intervals, yielding only minimal variations well within the required specifications. Pre-processing the data with the acoustic event builder takes about $10\,\rm{s}$ per $3\,\rm{h}$ data-taking run on a single CPU thread. The optimisation of the static parameters was run on 32 CPU threads requiring from several hours up to few days, depending on the number of new detector elements and the accuracy of the initial positions. Because the $\chi^2$ evaluations for individual 10-minute time windows are independent, this stage parallelises efficiently across multiple CPU threads. Since the static parameters are fixed for a detector geometry, this computational cost is incurred only once. In contrast, the optimisation of the dynamic parameters requires less than a second per $3\,\rm{h}$ data-taking run using a single CPU core. The parametrisation of the detector geometry results in a compact representation of the position calibration, requiring approximately $1\,\rm{GB}$ of disk space to store the dynamic detector parameters for $10,000$ runs of $3\,\rm{h}$ each. As a result, the dynamic detector geometry can be stored in memory during the reconstruction of optical events with negligible overhead.

\begin{figure*}[!tp]
    \centering

    \begin{subfigure}{\textwidth}
        \centering
        \includegraphics[width=\linewidth]{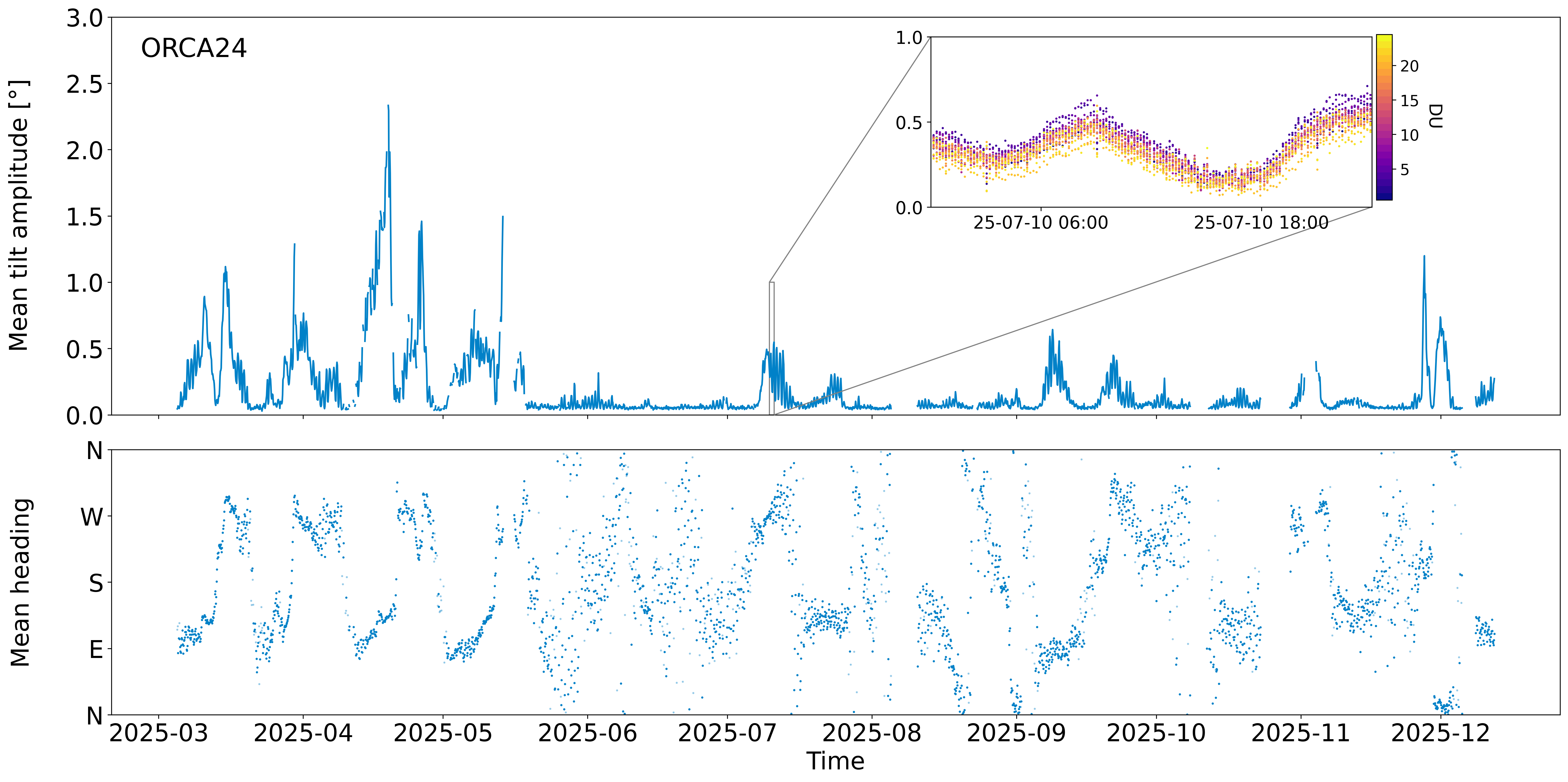}
        \caption{$249$ days of ORCA24}
        \label{fig: ORCA24_lifetime}
    \end{subfigure}

    \vspace{1em}

    \begin{subfigure}{\textwidth}
        \centering
        \includegraphics[width=\linewidth]{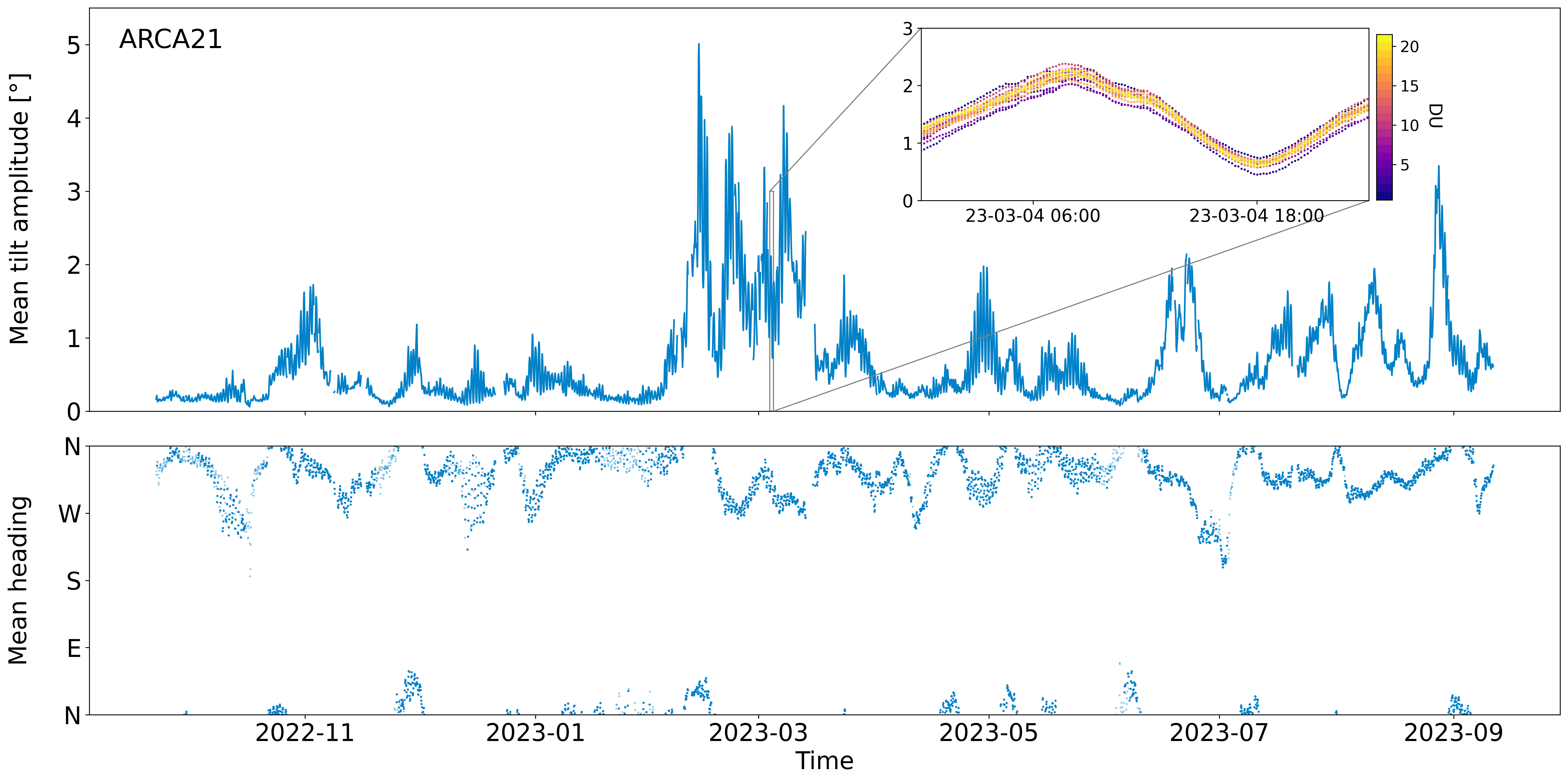}
        \caption{$308$ days of ARCA21}
        \label{fig: ARCA21_lifetime}
    \end{subfigure}

    \caption{Mean tilt and heading for the full lifetime of ORCA24 (a) and ARCA21 (b). Top: the mean tilt amplitude at the T-bar of the DUs, averaged over $2\,\rm{h}$ periods. In the zoom-in: the position calibration fit of all individual 10-minute time windows coloured by DU for a period of $24\,\rm{h}$. Bottom: the mean heading of the DUs.}
    \label{fig:lifetime}
\end{figure*}

The results of the position calibration as a function of time in ORCA and ARCA are shown in Figure \ref{fig: ORCA24_lifetime} and \ref{fig: ARCA21_lifetime}, respectively. The tilt amplitude, $\surd(T_x^2+T_y^2)$, and the heading of the DUs are shown, averaged over all DUs and $2\,\rm{h}$ periods of time. In the zoom-in the tilt amplitude for each DU is shown for the individual 10-minute time windows over a period of $24\,\rm{h}$. Both detectors experience periods with varying sea current strengths and directions. In ORCA24 the maximum tilt amplitude approaches $2.5\degree\;(43.6\,\rm{mrad})$, while the longer ARCA DUs reach tilt amplitudes of $5\degree\;(87.3\,\rm{mrad})$. These tilts correspond to a horizontal displacement of the top DOM of roughly $5\,\rm{m}$ and $33\,\rm{m}$ in ORCA and ARCA, respectively. In the zoom-in, a coherent movement of DUs can be observed. Moreover, the individual fits show a very continuous movement of the DUs, with only small changes between consecutive 10-minute time windows.

\begin{figure*}[!tp]
    \centering
    \includegraphics[width=\linewidth]{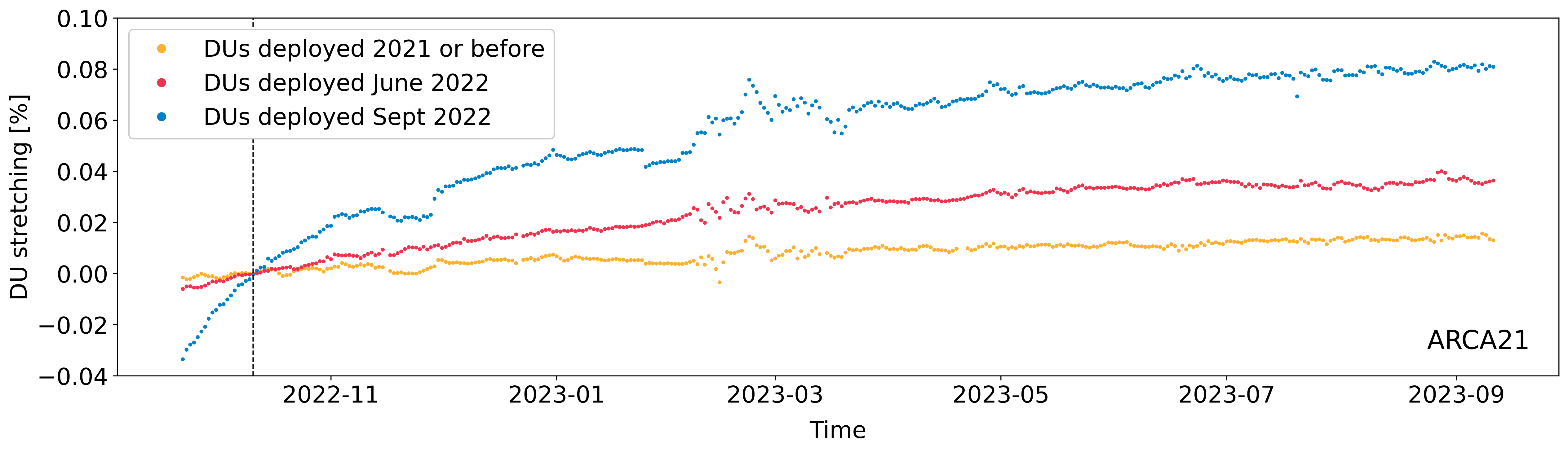}
    \caption{DU stretch parameter $\epsilon$ as a function of time for the full lifetime of ARCA21. The stretch is averaged over periods of $24\,\rm{h}$ and grouped by the deployment period of the DUs. Two DUs were deployed in September 2022, eleven DUs in June 2022 and eight DUs were deployed in 2021 or before. The black dashed line indicates the time of the start of the static position calibration procedure, where the stretch is set to $0\%$ for all DUs.}
    \label{fig: ARCA21_stretch}
\end{figure*}

In Figure \ref{fig: ARCA21_stretch}, the average DU stretching parameter $\epsilon$ as a function of time in ARCA is shown, summarised over periods of $24\,\rm{h}$ and grouped by the deployment period of the DUs. In ARCA21, two DUs were deployed in September 2022, eleven DUs were deployed in June 2022 and eight DUs were deployed in 2021 or earlier. Even though the Dyneema\textsuperscript{\textregistered} ropes are pre-stretched before deployment, it is observed that in the first months after deployment the DUs continue to stretch slightly. The stretching stabilises over time, but remains visible up to a year after deployment. Before starting the static position calibration procedure of a new detector geometry, the baseline length of earlier deployed DUs is updated according to their current stretching. This moment is indicated by the black dashed line, where the stretching of all DUs is set to $0\%$ by construction. Figure \ref{fig: ARCA21_stretch} shows that the Dyneema\textsuperscript{\textregistered} ropes of the DUs deployed in September 2022 stretch a total of approximately $0.12\%$ in the water, which corresponds to an elongation of just under $1\,\rm{m}$. Some fluctuations in the stretch parameter $\epsilon$ are visible, most noticeable around March 2023. Since Dyneema\textsuperscript{\textregistered} creep is an irreversible elongation process, downward fluctuations cannot be explained by creep. The fluctuations coincide with the periods in which the junction box beacons of ARCA21 were switched off and large sea currents were present. As a consequence, small fluctuations in the fit results are induced. The observed amplitude of the fluctuations is within specifications.

\begin{figure}[H]
    \centering
    \vspace{-5mm}
    \begin{subfigure}{\linewidth}
        \centering
        \includegraphics[width=0.9\linewidth]{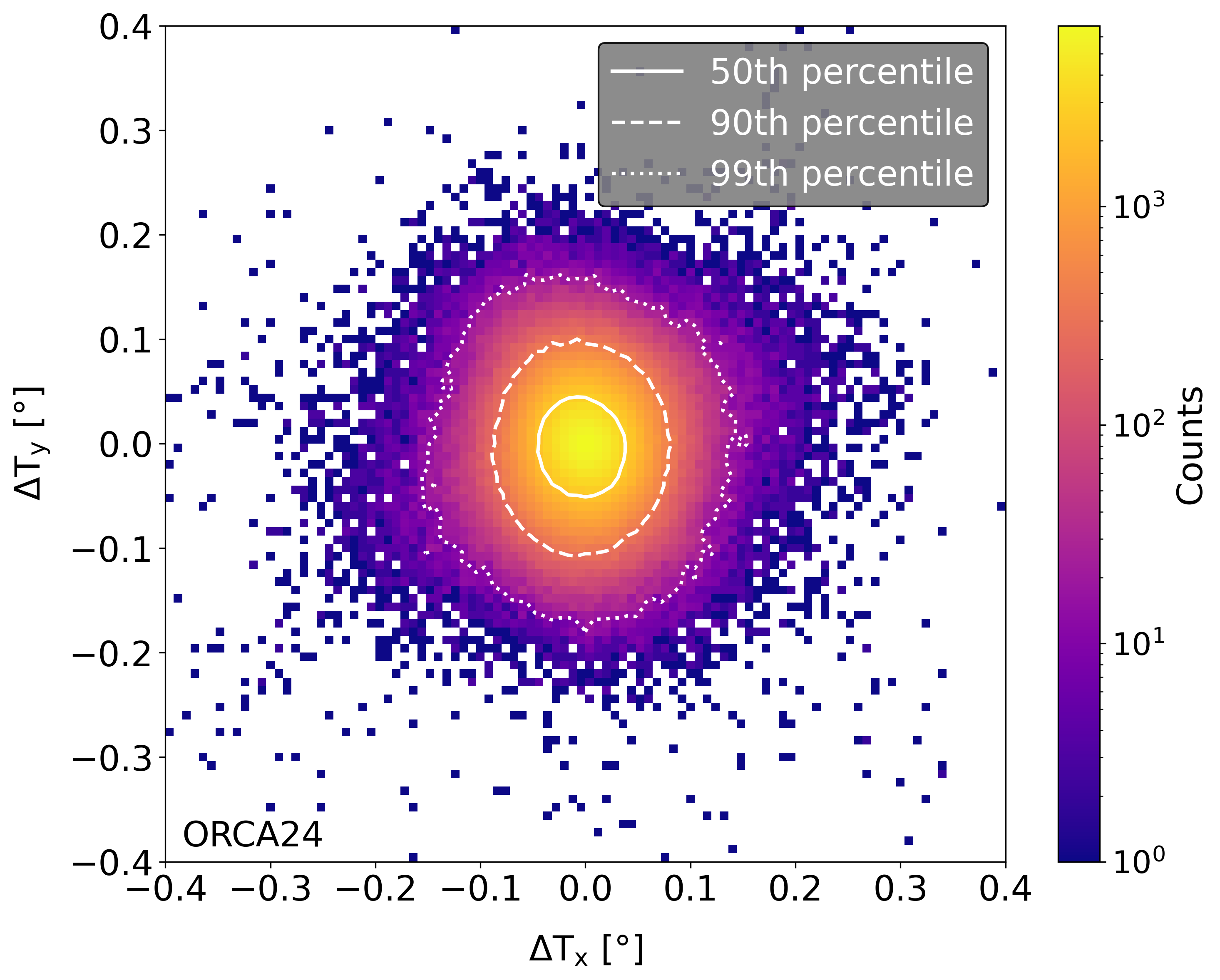}
        \caption{$249$ days of ORCA24}
        \label{fig: continuous_ORCA}
    \end{subfigure}

    \vspace{1mm}
    
    \begin{subfigure}{\linewidth}
        \centering
        \includegraphics[width=0.9\linewidth]{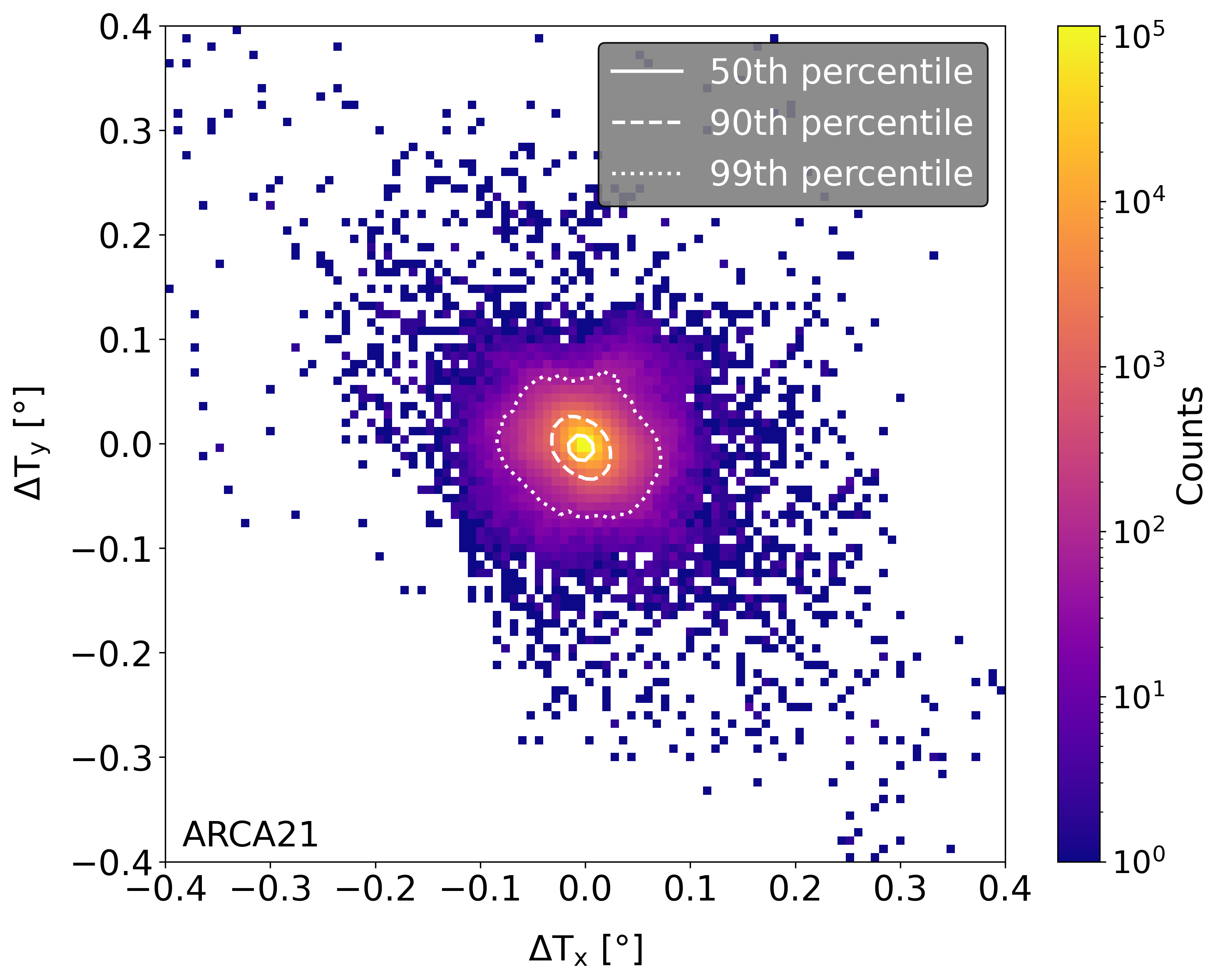}
        \caption{$308$ days of ARCA21}
        \label{fig: continuous_ARCA}
    \end{subfigure}
\caption{Distribution of the change in the tilt parameters $T_x$ and $T_y$ from two consecutive 10-minute fit time windows in ORCA24 (a) and ARCA21 (b). The results are obtained taking all DUs into account for the full lifetime of the detector configurations. The solid, dashed and dotted lines indicate the $50 \%$, $90\%$ and $99\%$ contours, respectively.}
\label{fig: continuity} 
\end{figure}

The influence of the 10-minute calibration cadence is shown in Figure \ref{fig: continuity}, displaying the distribution of changes in consecutive fits of $T_x$ and $T_y$ for all DUs in ORCA and ARCA. The solid, dashed and dotted lines indicate the $50\%$, $90\%$, and $99\%$ contours, respectively. In ORCA, the $90\%$ contour has a radius of roughly $0.1\degree$, while in ARCA the $90\%$ contour radius is approximately $0.05\degree$. The close agreement between consecutive, independently obtained fits demonstrates the self-consistency and stability of the position calibration fit. The small differences between successive fits further indicate that the detector motion is smooth on timescales of 10 minutes. Consequently, detector movements between successive calibration intervals are small enough that a 10-minute calibration cadence, together with linear interpolation between consecutive fits, is appropriate.

\begin{figure}[H]
    \centering
    \begin{subfigure}{\linewidth}
        \vspace{-8mm}
        \centering
        \includegraphics[width=0.95\linewidth]{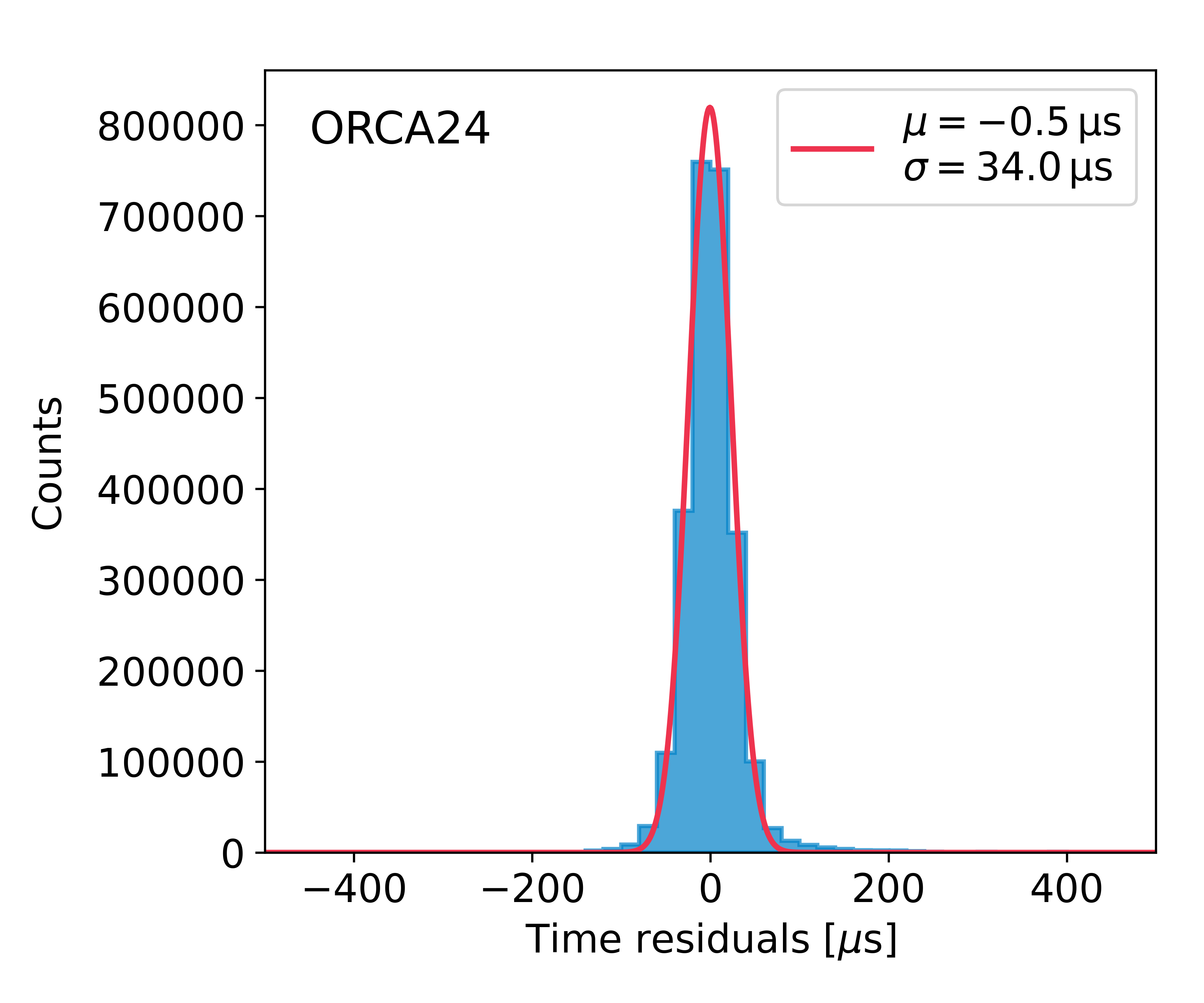}
        \vspace{-3mm}
        \caption{$30$ hours of ORCA24}
        \label{fig: time_residuals_ORCA}
    \end{subfigure}

    \vspace{-1mm}
    
    \begin{subfigure}{\linewidth}
        \centering
        \includegraphics[width=0.95\linewidth]{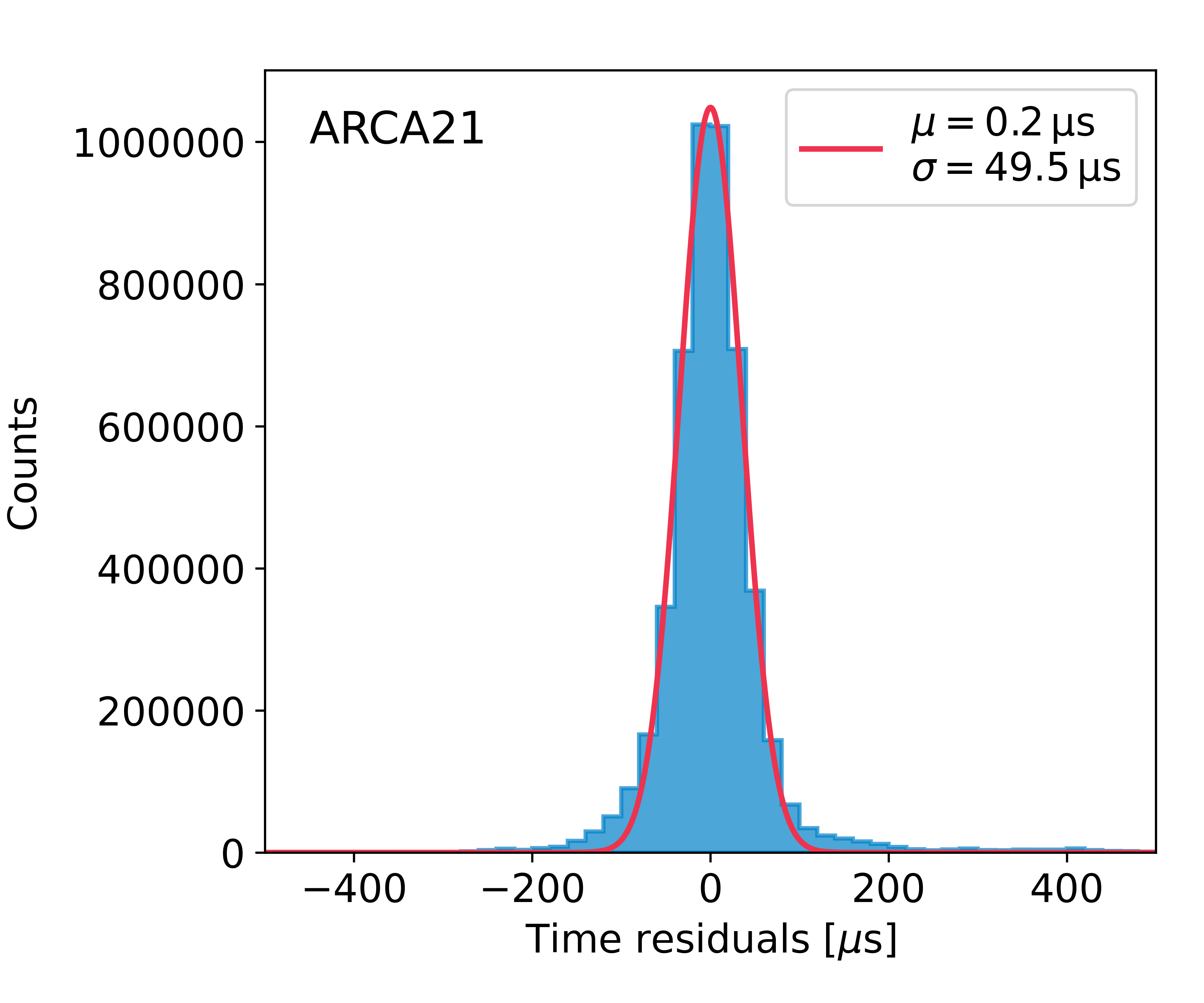}
        \vspace{-3mm}
        \caption{$30$ hours of ARCA21}
        \label{fig: time_residuals_ARCA}
    \end{subfigure}
\vspace{-5.5mm}
\caption{Distribution of the residuals between the expected and measured times of arrival of acoustic events in ORCA24 (a) and ARCA21 (b). Residuals are shown for a representative $30\,\rm{h}$ calibration period. The red line represents the Gaussian fit to the distribution. The corresponding values of its centre $\mu$ and width $\sigma$ are given in the legend.}
\label{fig: time_residuals} 
\end{figure}

The acoustic time residual distributions of the position calibration are shown for ORCA and ARCA in Figure \ref{fig: time_residuals}. The residual distribution between the expected and measured times of arrival for all DOMs is shown for a $30\,\rm{h}$ period and was verified to be stable over the full dataset. Gaussian fits are shown in red, with standard deviations of $34.0\,\rm{\micro s}$ and $49.5\,\rm{\micro s}$ for ORCA and ARCA, respectively. These distributions show that the positions predicted by the mechanical model are in good agreement with the observed times of arrival. Given the speed of sound in water of about $1500\,\rm{m/s}$, these time residuals correspond to path lengths of approximately $5.1\,\rm{cm}$ and $7.4\,\rm{cm}$ for ORCA and ARCA, respectively. Since each DOM position is determined from a fit to a large number $n_p$ of independent time of arrival measurements, the statistical uncertainty on the reconstructed position scales approximately as $\surd(1/n_p)$ relative to these path lengths and is therefore expected to be even smaller. These results demonstrate that the relative positioning accuracy satisfies the $20\,\rm{cm}$ requirement in both ORCA and ARCA.

\section{Conclusion}
The relative position calibration of the KM3NeT ORCA and ARCA detectors relies on an acoustic positioning system consisting of distributed beacons and acoustic receivers installed throughout the detector. A mechanical model describing the shape of the DUs under sea currents allows the detector geometry to be parametrised by a small set of static and dynamic parameters. The parameterisation significantly reduces the dimensionality of the position calibration, making a simultaneous global optimisation of all parameters computationally feasible while accounting for correlations between parameters. The parameters are determined through a two-stage procedure comprising a static position calibration followed by dynamic position updates every 10 minutes to track the swaying of the DUs under sea currents. This yields a compact and computationally efficient representation of the detector geometry as a function of time.

The procedure, applied to the ORCA24 and ARCA21 detector configurations, spanning 249 and 308 days of operation time respectively, shows that the DUs experience tilt amplitudes of up to $2.5\degree$ in ORCA and $5 \degree$ in ARCA under varying sea current conditions. The dynamicly reconstructed geometries, obtained in a 10-minute interval, evolve smoothly over time. This demonstrates the stability and self-consistency of the method and justifies the linear interpolation between successive fits. The acoustic time-residual distributions, with Gaussian widths of $34.0\,\rm{\micro s}$ in ORCA and $49.5\,\rm{\micro s}$ in ARCA, demonstrate good agreement between the reconstructed geometry and the acoustic data. Given a speed of sound of about $1500\,\rm{m/s}$, these timing residuals correspond to single-measurement path-length residuals of $5.1\,\rm{cm}$ for ORCA and $7.4\,\rm{cm}$ for ARCA. Since each DOM position is determined from many independent acoustic time of arrival measurements, the results indicate that the positioning performance comfortably satisfies the $20\,\rm{cm}$ accuracy requirement for neutrino event reconstruction. The results demonstrate that the KM3NeT acoustic calibration system, combined with the global fitting procedure presented here, provides a robust, scalable, and computationally efficient approach to relative detector positioning. This procedure has been applied to data acquired since 2020 and is well suited to the continued expansion of both ORCA and ARCA toward their final configurations.
\section{Acknowledgements}
{\sloppy
 \tolerance=9999
 \emergencystretch=5em
 \hyphenpenalty=0
 \exhyphenpenalty=0
 \hbadness=10000
The authors acknowledge the financial support of:
KM3NeT-INFRADEV2 project, funded by the European Union Horizon Europe Research and Innovation Programme under grant agreement No 101079679;
Funds for Scientific Research (FRS-FNRS), Francqui foundation, BAEF foundation.
Czech Science Foundation (GAČR 24-12702S);
Agence Nationale de la Recherche (contract ANR-15-CE31-0020), Centre National de la Recherche Scientifique (CNRS), Commission Europ\'eenne (FEDER fund and Marie Curie Program), LabEx UnivEarthS (ANR-10-LABX-0023 and ANR-18-IDEX-0001), Paris \^Ile-de-France Region, Normandy Region (Alpha, Blue-waves and Neptune), France,
The Provence-Alpes-Côte d'Azur Delegation for Research and Innovation (DRARI), the Provence-Alpes-Côte d'Azur region, the Bouches-du-Rhône Departmental Council, the Metropolis of Aix-Marseille Provence and the City of Marseille through the CPER 2021-2027 NEUMED project,
The CNRS Institut National de Physique Nucléaire et de Physique des Particules (IN2P3),
The ACME project funded by the European Union’s Horizon Europe Research and innovation programme under Grant Agreement No 101131928;
ERC MuSES project No 101142396); ERC starting grant MessMapp, under contract No. 949555.
The General Secretariat of Research and Innovation (GSRI), Greece;
Istituto Nazionale di Fisica Nucleare (INFN) and Ministero dell’Universit{\`a} e della Ricerca (MUR). KM3NeT4RR MUR Project National Recovery and Resilience Plan (NRRP), Mission 4 Component 2 Investment 3.1, Funded by the European Union – NextGenerationEU,CUP I57G21000040001, Concession Decree MUR No. n. Prot. 123 del 21/06/2022;
Ministry of Higher Education, Scientific Research and Innovation, Morocco, and the Arab Fund for Economic and Social Development, Kuwait;
Nederlandse organisatie voor Wetenschappelijk Onderzoek (NWO), the Netherlands;
International Research Agenda Programmes of the Foundation for Polish Science: AstroCeNT (MAB/2018/7), funded from the European Regional Development Fund, and Astrocent (FENG.02.01-IP.05-A015/25), co-financed by the European Union under the European Funds for Smart Economy 2021-2027 (FENG); and Teaming for Excellence grant Astrocent Plus (101137080) funded by the European Union with complementary national funding from the Ministry of Science and Higher Education (MNiSW/2025/DIR/811); the program "Excellence initiative—research university" for the AGH University of Krakow as well as the ARTIQ project (UMO-2021/01/2/ST6/00004 and ARTIQ/0004/2021);
Ministry of Education and Scientific Research, Romania
Slovak Research and Development Agency under Contract No. APVV-22-0413; Ministry of Education, Research, Development and Youth of the Slovak Republic;
MICIU for PID2024-156285NB-C41, -C42- C43, funded by MICIU/AEI/10.13039 /501100011033 and by FEDER, EU; Generalitat Valenciana for CIDEGENT/2020/049, CIDEGENT/2021/23, CIDEIG/2023/20, CIPROM/2023/51, CIAICO/2026/172 and INNVA1/2024/110 (IVACE+i), and Fundaci\'{o}n Bancaria La Caixa (ID 100010434), for LCF/BQ/PI25/12100025, Spain;
Khalifa University internal grants (ESIG-2023-008, RIG-2023-070 and RIG-2024-047), United Arab Emirates;
The European Union's Horizon 2020 Research and Innovation Programme (ChETEC-INFRA - Project no. 101008324).
Views and opinions expressed are those of the author(s) only and do not necessarily reflect those of the European Union or the European Research Council. Neither the European Union nor the granting authority can be held responsible for them.
\par}

\printbibliography

@misc{colmar_italia_digital_2019,
	title = {Digital {Hydrophone} {DG1330}},
	url = {https://www.colmaritalia.it/hydrophone-dg1330/},
	language = {en-GB},
	urldate = {2026-11-12},
	journal = {Digital Hydrophone DG1330},
	author = {co.l.mar. Italia},
	month = jun,
	year = {2019},
}

@article{aiello_km3net_2019,
	title = {{KM3NeT} front-end and readout electronics system: hardware, firmware, and software},
	volume = {5},
	issn = {2329-4124},
	shorttitle = {{KM3NeT} front-end and readout electronics system},
	url = {https://www.spiedigitallibrary.org/journals/Journal-of-Astronomical-Telescopes-Instruments-and-Systems/volume-5/issue-04/046001/KM3NeT-front-end-and-readout-electronics-system--hardware-firmware/10.1117/1.JATIS.5.4.046001},
	doi = {10.1117/1.JATIS.5.4.046001},
	language = {en},
	number = {4},
	urldate = {2026-12-14},
	journal = {Journal of Astronomical Telescopes, Instruments, and Systems},
	publisher = {SPIE},
	author = {Aiello, Sebastiano and Ameli, Fabrizio and Margiotta, Annarita and Andre, Michel and Androulakis, Giorgos and Anghinolfi, Marco and Marinelli, Antonio and Anton, Gisela and Ardid, Miquel and Markou, Christos and Aublin, Julien and Bagatelas, Christos and Martignac, Gregory and Barbarino, Giancarlo and Baret, Bruny and Martin, Lilian and Pree, Suzan Basegmez du and Belias, Anastasios and Martínez-Mora, Juan A. and Bendahman, Meriem and Berbee, Edward and Berg, Ad M. van den and Bertin, Vincent and Martini, Agnese and Beveren, Vincent van and Biagi, Simone and Biagioni, Andrea and Marzaioli, Fabio and Bissinger, Matthias and Bos, Pascal and Mazzou, Safaa and Boumaaza, Jihad and Bourret, Simon and Mele, Rosa and Bouta, Mohammed and Melis, Karel W. and Bouvet, Gilles and Bouwhuis, Mieke and Migliozzi, Pasquale and Bozza, Cristiano and Brânzaş, Horea and Migneco, Emilio and Briel, Max M. and Bruchner, Marc and Mijakowski, Piotr and Bruijn, Ronald and Brunner, Jurgen and Miranda, Luis S. and Buis, Ernst-Jan and Buompane, Raffaele and Mollo, Carlos M. and Busto, Jose and Calvo, David and Morganti, Mauro and Capone, Antonio and Celli, Silvia and Moser, Michael and Chabab, Mohamed and Chau, Nhan and Moussa, Abdelilah and Cherubini, Silvio and Chiarella, Vitaliano and Muller, Rasa and Chiarusi, Tommaso and Circella, Marco and Cocimano, Rosanna and Musico, Paolo and Coelho, Joao A. B. and Coleiro, Alexis and Musumeci, Mario and Molla, Marta C. and Colonges, Stephane and Nauta, Lodewijk and Coniglione, Rosa and Coyle, Paschal and Navas, Sergio and Creusot, Alexandre and Cuttone, Giacomo and Nicolau, Carlo A. and D’Amico, Antonio and D’Onofrio, Antonio and Nielsen, Christine and Dallier, Richard and Palma, Mauro De and Fearraigh, Brian Ó and Palma, Irene Di and Díaz, Antonio F. and Organokov, Mukharbek and Diego-Tortosa, Didac and Distefano, Carla and Orlando, Angelo and Domi, Alba and Panagopoulos, Vasilis and Donà, Roberto and Donzaud, Corinne and Dornic, Damien and Dörr, Manuel and Papalashvili, Gogita and Durocher, Mora and Eberl, Thomas and Papaleo, Riccardo and Eeden, Thijs van and Bojaddaini, Imad El and Pastore, Cosimo and Eljarrari, Hassnae and Elsaesser, Dominik and Păvălaş, Gabriela E. and Enzenhöfer, Alexander and Fermani, Paolo and Pellegrini, Giuliano and Ferrara, Giovanna and Filipovic, Miroslav D. and Fusco, Luigi A. and Gajanana, Deepak and Pellegrino, Carmelo and Gal, Tamas and Soto, Alfonso Garcia and Garufi, Fabio and Perrin-Terrin, Mathieu and Gialanella, Lucio and Piattelli, Paolo and Giorgio, Emidio and Gozzini, Sara R. and Gracia, Rodrigo and Pieterse, Camiel and Graf, Kay and Grasso, Dario and Grégoire, Timothee and Grella, Giuseppe and Pikounis, Konstantinos and Guderian, Daniel and Guidi, Carlo and Hallmann, Steffen and Pisanti, Ofelia and Hamdaoui, Hassane and Poirè, Chiara and Haren, Hans van and Heijboer, Aart and Polydefki, Georgia and Hekalo, Amar and Popa, Vlad and Hernández-Rey, Universitat de València and Hofestädt, Jannik and Post, Maarten and Huang, Feifei and Santiago, Enrique H. and Pradier, Thierry and Illuminati, Giulia and James, Clancy W. and Pühlhofer, Gerd and Jansweijer, Peter and Pulvirenti, Sara and Jongen, Martijn and Jong, Maartin de and Quinn, Liam and Jong, Paul de and Kadler, Matthias and Kalaczyński, Piotr and Kalekin, Oleg and Raffaelli, Fabrizio and Katz, Uli F. and Chowdhury, Nafis R. Khan and Randazzo, Nunzio and Knaap, Frits van der and Rapicavoli, Antonio and Koffeman, Els N. and Kooijman, Paul and Razzaque, Soebur and Kouchner, Antoine and Kreter, Michael and Kulikovskiy, Vladimir and Lahmann, Robert and Real, Diego and Larosa, Giuseppina and Breton, Remy Le and Reck, Stefan and Leone, Francesco and Leonora, Emanuele and Reubelt, Jonas and Levi, Giuseppe and Lincetto, Massimiliano and Clark, Miles Lindsey and Riccobene, Giorgio and Lonardo, Alessandro and Richer, Marc and Longhitano, Fabio and Rigalleau, Louis M. and Lopez-Coto, Daniel and Maggi, Giuliano and Rovelli, Alberto and Mańczak, Jerzy and Mannheim, Karl and Salvadori, Ilenia and Margiotta, Annarita and Marinelli, Antonio and Samtleben, Dorothea F. E. and Markou, Christos and Martignac, Gregory and Martin, Lilian and Losa, Agustin Sánchez and Martínez-Mora, Juan A. and Martini, Agnese and Sanguineti, Matteo and Marzaioli, Fabio and Santangelo, Andrea and Mazzou, Safaa and Mele, Rosa and Santonocito, Domenico and Melis, Karel W. and Migliozzi, Pasquale and Sapienza, Piera and Migneco, Emilio and Mijakowski, Piotr and Schmelling, Jan-Willem and Miranda, Luis S. and Mollo, Carlos M. and Schnabel, Jutta and Morganti, Mauro and Moser, Michael and Moussa, Abdelilah and Sciacca, Virginia and Muller, Rasa and Musico, Paolo and Seneca, Jordan and Musumeci, Mario and Nauta, Lodewijk and Sgura, Irene and Navas, Sergio and Shanidze, Rezo and Nicolau, Carlo A. and Nielsen, Christine and Fearraigh, Brian Ó and Sharma, Ankur and Organokov, Mukharbek and Orlando, Angelo and Simeone, Francesco and Panagopoulos, Vasilis and Papalashvili, Gogita and Sinopoulou, Anna and Papaleo, Riccardo and Pastore, Cosimo and Păvălaş, Gabriela E. and Spisso, Bernardino and Pellegrini, Giuliano and Pellegrino, Carmelo and Perrin-Terrin, Mathieu and Spurio, Maurizio and Piattelli, Paolo and Pieterse, Camiel and Stavropoulos, Dimitris and Pikounis, Konstantinos and Pisanti, Ofelia and Steijger, Jos and Poirè, Chiara and Stellacci, Simona M. and Polydefki, Georgia and Popa, Vlad and Strandberg, Bruno and Post, Maarten and Pradier, Thierry and Stransky, Dominik and Pühlhofer, Gerd and Pulvirenti, Sara and Taiuti, Mauro and Quinn, Liam and Raffaelli, Fabrizio and Tayalati, Yahya and Randazzo, Nunzio and Rapicavoli, Antonio and Tenllado, Enrique and Razzaque, Soebur and Real, Diego and Reck, Stefan and Reubelt, Jonas and Thakore, Tarak and Riccobene, Giorgio and Richer, Marc and Timmer, Paul and Rigalleau, Louis M. and Rovelli, Alberto and Salvadori, Ilenia and Samtleben, Dorothea F. E. and Tingay, Steven and Losa, Agustin Sánchez and Sanguineti, Matteo and Tzamarias, Ekaterini and Santangelo, Andrea and Santonocito, Domenico and Tzanetatos, Dimitrios and Sapienza, Piera and Schmelling, Jan-Willem and Elewyck, Veronique Van and Schnabel, Jutta and Sciacca, Virginia and Versari, Federico and Seneca, Jordan and Viola, Salvo and Sgura, Irene and Shanidze, Rezo and Vivolo, Daniele and Sharma, Ankur and Simeone, Francesco and Wasseige, Gwenhael de and Sinopoulou, Anna and Spisso, Bernardino and Spurio, Maurizio and Stavropoulos, Dimitris and Wilms, Jörn and Steijger, Jos and Stellacci, Simona M. and Wojaczyński, Rafał and Strandberg, Bruno and Stransky, Dominik and Wolf, Els de and Taiuti, Mauro and Tayalati, Yahya and Zaborov, Dmitry and Tenllado, Enrique and Thakore, Tarak and Timmer, Paul and Tingay, Steven and Zegarelli, Angela and Tzamarias, Ekaterini and Tzanetatos, Dimitrios and Zornoza, Juan D. and Elewyck, Veronique Van and Versari, Federico and Zúñiga, Juan and Viola, Salvo and Vivolo, Daniele and Wasseige, Gwenhael de and Wilms, Jörn and Wojaczyński, Rafał and Wolf, Els de and Zaborov, Dmitry and Zegarelli, Angela and Zornoza, Juan D. and Zúñiga, Juan},
	month = dec,
	year = {2019},
	pages = {046001},
}

@inproceedings{le_breton_calibration_2021,
	title = {The {Calibration} {Units} of {KM3NeT}},
	volume = {395},
	doi = {10.22323/1.395.1096},
	language = {en},
	booktitle = {Proceedings of 37th {International} {Cosmic} {Ray} {Conference} — {PoS}({ICRC2021})},
	author = {Le Breton, R. and Billault, M and Boutonnet, C and Champion, C and Colonges, S and Creusot, A and Henry, S and Ilioni, A and Keller, P and Lagier, P and Lahmann, R and Lesrel, J and Clark, M Lindsey and Riccobene, G and Royon, J and Samtleben, D and Elewyck, V Van},
	year = {2021},
	pages = {1096},
}

@misc{sensor_technology_ltd_ffr-sx30_nodate,
	title = {{FFR}-{SX30} transducer datasheet},
	url = {https://sensortechcanada.com/wp-content/uploads/2019/01/SX30-FR-spec-sheet.pdf},
	author = {Sensor Technology Ltd.},
}

@inproceedings{scappuzzo_improved_2022,
	title = {An improved acoustic station for deep-sea long-term measurements},
	url = {https://ieeexplore.ieee.org/document/9950974},
	doi = {10.1109/MetroSea55331.2022.9950974},
	urldate = {2026-11-17},
	booktitle = {2022 {IEEE} {International} {Workshop} on {Metrology} for the {Sea}; {Learning} to {Measure} {Sea} {Health} {Parameters} ({MetroSea})},
	author = {Scappuzzo, Sergio Sciré and Biagi, Simone and Ameli, Fabrizio and Caruso, Cinzia and Cuttone, Giacomo and D'Aleo, Roberto and Felice, Fabiano and Giorgio, Emidio and Italiano, Francesco and Lazzaro, Gianluca and Litrico, Pietro and Longo, Manfredi and Meschis, Marco and Mongelli, Maurizio and Nicolau, Carlo and Orlando, Angelo and Passarello, Santi and Pulvirenti, Sara and Sciuto, Davide and Sgura, Irene and Traina, Domenico},
	month = oct,
	year = {2022},
	pages = {506--510},
}

@misc{sea-bird_scientific_sbe_nodate,
	title = {{SBE} 19plus {V2} {SeaCAT} {CTD}},
	url = {https://www.seabird.com/products/sbe-19plus-v2-seacat-ctd},
	language = {en},
	urldate = {2026-11-16},
	author = {Sea-Bird Scientific},
}

@misc{sea-bird_scientific_sbe_nodate-1,
	title = {{SBE} 911plus {CTD}},
	url = {https://www.seabird.com/products/sbe-911plus-ctd},
	language = {en},
	urldate = {2026-11-16},
	author = {Sea-Bird Scientific},
}

@article{llorens_sound_2012,
	title = {The sound emission board of the {KM3NeT} acoustic positioning system},
	volume = {7},
	issn = {1748-0221},
	url = {https://iopscience.iop.org/article/10.1088/1748-0221/7/01/C01001},
	doi = {10.1088/1748-0221/7/01/C01001},
	language = {en},
	number = {01},
	urldate = {2026-11-12},
	journal = {Journal of Instrumentation},
	author = {Llorens, C D and Ardid, M and Sogorb, T and Bou-Cabo, M and Martínez-Mora, J A and Larosa, G and Adrián-Martínez, S},
	month = jan,
	year = {2012},
	pages = {C01001--C01001},
}

@article{viola_characterisation_2016,
	title = {Characterisation and testing of the {KM3NeT} acoustic positioning system},
	volume = {116},
	issn = {2100-014X},
	url = {http://www.epj-conferences.org/10.1051/epjconf/201611603006},
	doi = {10.1051/epjconf/201611603006},
	language = {en},
	urldate = {2026-11-12},
	journal = {EPJ Web of Conferences},
	author = {Viola, S. and Simeone, F. and Saldaña, M.},
	editor = {Capone, A. and De Bonis, G. and Di Palma, I. and Perrina, C.},
	year = {2016},
	pages = {03006},
}

@article{aiello_measurement_2024,
	title = {Measurement of neutrino oscillation parameters with the first six detection units of {KM3NeT}/{ORCA}},
	volume = {2024},
	issn = {1029-8479},
	url = {https://doi.org/10.1007/JHEP10(2024)206},
	doi = {10.1007/JHEP10(2024)206},
	language = {en},
	number = {10},
	urldate = {2026-10-02},
	journal = {Journal of High Energy Physics},
	author = {Aiello, S. and Albert, A. and Alhebsi, A. R. and Alshamsi, M. and Alves Garre, S. and Ambrosone, A. and Ameli, F. and Andre, M. and Aphecetche, L. and Ardid, M. and Ardid, S. and Atmani, H. and Aublin, J. and Badaracco, F. and Bailly-Salins, L. and Bardačová, Z. and Baret, B. and Bariego-Quintana, A. and Becherini, Y. and Bendahman, M. and Benfenati, F. and Benhassi, M. and Bennani, M. and Benoit, D. M. and Berbee, E. and Bertin, V. and Biagi, S. and Boettcher, M. and Bonanno, D. and Bouasla, A. B. and Boumaaza, J. and Bouta, M. and Bouwhuis, M. and Bozza, C. and Bozza, R. M. and Brânzaş, H. and Bretaudeau, F. and Breuhaus, M. and Bruijn, R. and Brunner, J. and Bruno, R. and Buis, E. and Buompane, R. and Busto, J. and Caiffi, B. and Calvo, D. and Capone, A. and Carenini, F. and Carretero, V. and Cartraud, T. and Castaldi, P. and Cecchini, V. and Celli, S. and Cerisy, L. and Chabab, M. and Chen, A. and Cherubini, S. and Chiarusi, T. and Circella, M. and Cocimano, R. and Coelho, J. A. B. and Coleiro, A. and Condorelli, A. and Coniglione, R. and Coyle, P. and Creusot, A. and Cuttone, G. and Dallier, R. and De Benedittis, A. and De Martino, B. and De Wasseige, G. and Decoene, V. and Del Rosso, I. and Di Mauro, L. S. and Di Palma, I. and Díaz, A. F. and Diego-Tortosa, D. and Distefano, C. and Domi, A. and Donzaud, C. and Dornic, D. and Drakopoulou, E. and Drouhin, D. and Ducoin, J.-G. and Dvornický, R. and Eberl, T. and Eckerová, E. and Eddymaoui, A. and van Eeden, T. and Eff, M. and van Eijk, D. and El Bojaddaini, I. and El Hedri, S. and Ellajosyula, V. and Enzenhöfer, A. and Ferrara, G. and Filipović, M. D. and Filippini, F. and Franciotti, D. and Fusco, L. A. and Gagliardini, S. and Gal, T. and García Méndez, J. and Garcia Soto, A. and Gatius Oliver, C. and Geißelbrecht, N. and Genton, E. and Ghaddari, H. and Gialanella, L. and Gibson, B. K. and Giorgio, E. and Goos, I. and Goswami, P. and Gozzini, S. R. and Gracia, R. and Guidi, C. and Guillon, B. and Gutiérrez, M. and Haack, C. and van Haren, H. and Heijboer, A. and Hennig, L. and Hernández-Rey, J. J. and Idrissi Ibnsalih, W. and Illuminati, G. and Joly, D. and de Jong, M. and de Jong, P. and Jung, B. J. and Kistauri, G. and Kopper, C. and Kouchner, A. and Kovalev, Y. Y. and Kueviakoe, V. and Kulikovskiy, V. and Kvatadze, R. and Labalme, M. and Lahmann, R. and Lamoureux, M. and Larosa, G. and Lastoria, C. and Lazo, A. and Le Stum, S. and Lehaut, G. and Lemaître, V. and Leonora, E. and Lessing, N. and Levi, G. and Lindsey Clark, M. and Longhitano, F. and Magnani, F. and Majumdar, J. and Malerba, L. and Mamedov, F. and Mańczak, J. and Manfreda, A. and Marconi, M. and Margiotta, A. and Marinelli, A. and Markou, C. and Martin, L. and Mastrodicasa, M. and Mastroianni, S. and Mauro, J. and Miele, G. and Migliozzi, P. and Migneco, E. and Mitsou, M. L. and Mollo, C. M. and Morales-Gallegos, L. and Moussa, A. and Mozun Mateo, I. and Muller, R. and Musone, M. R. and Musumeci, M. and Navas, S. and Nayerhoda, A. and Nicolau, C. A. and Nkosi, B. and Fearraigh, B. Ó and Oliviero, V. and Orlando, A. and Oukacha, E. and Paesani, D. and Palacios González, J. and Papalashvili, G. and Parisi, V. and Pastor Gomez, E. J. and Păun, A. M. and Păvălaş, G. E. and Peña Martínez, S. and Perrin-Terrin, M. and Pestel, V. and Pestes, R. and Piattelli, P. and Plavin, A. and Poirè, C. and Popa, V. and Pradier, T. and Prado, J. and Pulvirenti, S. and Quiroz-Rangel, C. A. and Randazzo, N. and Razzaque, S. and Rea, I. C. and Real, D. and Riccobene, G. and Robinson, J. and Romanov, A. and Ros, E. and Šaina, A. and Salesa Greus, F. and Samtleben, D. F. E. and Sánchez Losa, A. and Sanfilippo, S. and Sanguineti, M. and Santonocito, D. and Sapienza, P. and Schnabel, J. and Schumann, J. and Schutte, H. M. and Seneca, J. and Sgura, I. and Shanidze, R. and Sharma, A. and Shitov, Y. and Šimkovic, F. and Simonelli, A. and Sinopoulou, A. and Spisso, B. and Spurio, M. and Stavropoulos, D. and Štekl, I. and Stellacci, S. M. and Taiuti, M. and Tayalati, Y. and Thiersen, H. and Thoudam, S. and Tosta e Melo, I. and Trocmé, B. and Tsourapis, V. and Tudorache, A. and Tzamariudaki, E. and Ukleja, A. and Vacheret, A. and Valsecchi, V. and Van Elewyck, V. and Vannoye, G. and Vasileiadis, G. and Vazquez de Sola, F. and Veutro, A. and Viola, S. and Vivolo, D. and van Vliet, A. and de Wolf, E. and Lhenry-Yvon, I. and Zavatarelli, S. and Zegarelli, A. and Zito, D. and Zornoza, J. D. and Zúñiga, J. and Zywucka, N. and {The KM3NeT collaboration}},
	month = oct,
	year = {2024},
	pages = {206},
}

@article{aiello_observation_2025,
	title = {Observation of an ultra-high-energy cosmic neutrino with {KM3NeT}},
	volume = {638},
	copyright = {2025 The Author(s)},
	issn = {1476-4687},
	url = {https://www.nature.com/articles/s41586-024-08543-1},
	doi = {10.1038/s41586-024-08543-1},
	language = {en},
	number = {8050},
	urldate = {2026-10-02},
	journal = {Nature},
	publisher = {Nature Publishing Group},
	author = {Aiello, S. and Albert, A. and Alhebsi, A. R. and Alshamsi, M. and Alves Garre, S. and Ambrosone, A. and Ameli, F. and Andre, M. and Anghinolfi, M. and Aphecetche, L. and Ardid, M. and Ardid, S. and Argüelles, C. and Atmani, H. and Aublin, J. and Badaracco, F. and Bailly-Salins, L. and Bardačová, Z. and Baret, B. and Bariego-Quintana, A. and Becherini, Y. and Bendahman, M. and Benfenati Gualandi, F. and Benhassi, M. and Bennani, M. and Benoit, D. M. and Berbee, E. and Bertin, V. and Biagi, S. and Boettcher, M. and Bonanno, D. and Bouasla, A. B. and Boumaaza, J. and Bouta, M. and Bouwhuis, M. and Bozza, C. and Bozza, R. M. and Brânzaş, H. and Bretaudeau, F. and Breuhaus, M. and Bruijn, R. and Brunner, J. and Bruno, R. and Buis, E. and Buompane, R. and Buson, S. and Busto, J. and Caiffi, B. and Calvo, D. and Capone, A. and Carenini, F. and Carretero, V. and Cartraud, T. and Castaldi, P. and Cecchini, V. and Celli, S. and Cerisy, L. and Chabab, M. and Chen, A. and Cherubini, S. and Chiarusi, T. and Circella, M. and Cocimano, R. and Coelho, J. A. B. and Coleiro, A. and Colonges, S. and Condorelli, A. and Coniglione, R. and Coyle, P. and Creusot, A. and Cuttone, G. and D’Amico, A. and Dallier, R. and De Benedittis, A. and De Martino, B. and De Wasseige, G. and Decoene, V. and Del Rosso, I. and Di Mauro, L. S. and Di Palma, I. and Diaz, A. F. and Diego-Tortosa, D. and Distefano, C. and Domi, A. and Donzaud, C. and Dornic, D. and Drakopoulou, E. and Drouhin, D. and Ducoin, J.-G. and Dvornický, R. and Eberl, T. and Eckerová, E. and Eddymaoui, A. and van Eeden, T. and Eff, M. and van Eijk, D. and El Bojaddaini, I. and El Hedri, S. and Ellajosyula, V. and Enzenhöfer, A. and Ferrara, G. and Filipović, M. D. and Filippini, F. and Franciotti, D. and Fusco, L. A. and Gagliardini, S. and Gal, T. and García Méndez, J. and Garcia Soto, A. and Gatius Oliver, C. and Geißelbrecht, N. and Genton, E. and Ghaddari, H. and Gialanella, L. and Gibson, B. K. and Giorgio, E. and Goos, I. and Goswami, P. and Gozzini, S. R. and Gracia, R. and Graf, K. and Guidi, C. and Guillon, B. and Gutiérrez, M. and Haack, C. and van Haren, H. and Heijboer, A. and Hennig, L. and Henry, S. and Hernández-Rey, J. J. and Idrissi Ibnsalih, W. and Ilioni, A. and Illuminati, G. and Joly, D. and de Jong, M. and de Jong, P. and Jung, B. J. and Kalaczyński, P. and Kalekin, O. and Kamp, N. and Katz, U. F. and Kistauri, G. and Kopper, C. and Kouchner, A. and Kovalev, Y. Y. and Kueviakoe, V. and Kulikovskiy, V. and Kvatadze, R. and Labalme, M. and Lahmann, R. and Lamoureux, M. and Lancelin, S. and Larosa, G. and Lastoria, C. and Lazar, J. and Lazo, A. and Le Stum, S. and Lehaut, G. and Lemaitre, V. and Leonora, E. and Lessing, N. and Levi, G. and Lincetto, M. and Lindsey Clark, M. and Longhitano, F. and Lumb, N. and Magnani, F. and Majumdar, J. and Malerba, L. and Mamedov, F. and Manfreda, A. and Marconi, M. and Margiotta, A. and Marinelli, A. and Markou, C. and Martin, L. and Marzaioli, F. and Mastrodicasa, M. and Mastroianni, S. and Mauro, J. and Miele, G. and Migliozzi, P. and Migneco, E. and Mitsou, M. L. and Mollo, C. M. and Mongelli, M. and Morales-Gallegos, L. and Moussa, A. and Mozun Mateo, I. and Muller, R. and Musone, M. R. and Musumeci, M. and Navas, S. and Nayerhoda, A. and Nicolau, C. A. and Nkosi, B. and Fearraigh, B. Ó and Oliviero, V. and Orlando, A. and Oukacha, E. and Paesani, D. and Palacios González, J. and Papalashvili, G. and Paries, C. and Parisi, V. and Pastor Gomez, E. J. and Pastore, C. and Păun, A. M. and Păvălaş, G. E. and Peña Martínez, S. and Perrin-Terrin, M. and Pestel, V. and Pestes, R. and Pfeiffer, L. and Piattelli, P. and Plavin, A. and Poirè, C. and Popa, V. and Pradier, T. and Prado, J. and Pulvirenti, S. and Quiroz-Rangel, C. A. and Randazzo, N. and Razzaque, S. and Rea, I. C. and Real, D. and Riccobene, G. and Robinson, J. and Romanov, A. and Ros, E. and Šaina, A. and Salesa Greus, F. and Samtleben, D. F. E. and Sánchez Losa, A. and Sanfilippo, S. and Sanguineti, M. and Santonocito, D. and Sapienza, P. and Schmelling, J. and Schnabel, J. and Schumann, J. and Schutte, H. M. and Seneca, J. and Sennan, N. and Sevle, P. and Sgura, I. and Shanidze, R. and Sharma, A. and Shitov, Y. and Šimkovic, F. and Simonelli, A. and Sinopoulou, A. and Spisso, B. and Spurio, M. and Stavropoulos, D. and Štekl, I. and Taiuti, M. and Tayalati, Y. and Thiersen, H. and Thoudam, S. and Tosta e Melo, I. and Trocmé, B. and Tsourapis, V. and Tudorache, A. and Tzamariudaki, E. and Ukleja, A. and Vacheret, A. and Valsecchi, V. and Van Elewyck, V. and Vannoye, G. and Vasileiadis, G. and Vazquez de Sola, F. and Verilhac, C. and Veutro, A. and Viola, S. and Vivolo, D. and van Vliet, A. and Wen, A. Y. and de Wolf, E. and Lhenry-Yvon, I. and Zavatarelli, S. and Zegarelli, A. and Zito, D. and Zornoza, J. D. and Zúñiga, J. and Zywucka, N. and {The KM3NeT Collaboration}},
	month = feb,
	year = {2025},
	pages = {376--382},
}

@misc{bagley_p_km3net_2010,
	title = {{KM3NeT} {Technical} {Design} {Report} for a {Deep}-{Sea} {Research} {Infrastructure} in the {Mediterranean} {Sea} {Incorporating} a {Very} {Large} {Volume} {Neutrino} {Telescope}},
	url = {https://www.km3net.org/wp-content/uploads/2023/05/KM3NeT_DS_TDR-published-in-2010.pdf},
	language = {en},
	urldate = {2026-09-09},
	author = {{Bagley, P.} and {Craig, J.} and {Holford, A.} and {Jamieson, A.} and {Niedzielski, T.} and {Priede, I. G.} and {de Bell, M.} and {Koopstra, J.} and {Lim, G.} and {de Wolf, E.} and {Baret, B.} and {Donzaud, C.} and {Kouchner, A.} and {Van Elewyck, V.} and {Anassontzis, E. G.} and {Resvanis, L. K.} and {Anvar, S.} and {Chateau, F.} and {Chaleil, Th.} and {Decock, G.} and {Delagnes, E.} and {Druillole, F.} and {Durand, D.} and {Gautard, V.} and {Giraud, J.} and {Grenier, I.} and {Guilloux, F.} and {Karolak, M.} and {Kestener, P.} and {Lamare, P.} and {Le Provost, H.} and {Lotrus, P.} and {Loucatos, S.} and {Louis, F.} and {Maurin, G.} and {Monmarthe, E.} and {Moscoso, L.} and {Naumann, Ch.} and {Schuller, J.-P.} and {Schussler, F.} and {Stolarczyk, Th.} and {Vallage, B.} and {Vannoni, G.} and {Vernin, P.} and {Zonca, E.} and {Rabouille, C.} and {Bacciola, D.} and {Borghini, M.} and {Fassin, M.} and {Gasparini, G. P.} and {Schroeder, K.} and {Sparnocchia, S.} and {Traverso, P.} and {Ageron, M.} and {Aubert, J.-J.} and {Bertin, V.} and {Beurthey, S.} and {Billault, M.} and {Brown, A.} and {Brunner, J.} and {Busto, J.} and {Caillat, L.} and {Calzas, A.} and {Carr, J.} and {Cosquer, A.} and {Coyle, P.} and {Curtil, C.} and {Dornic, D.} and {Ernenwein, J.-P.} and {Escoffier, S.} and {Gensolen, F.} and {Gojak, C.} and {Hallewell, G.} and {Keller, P.} and {Lagier, P.} and {Payre, P.} and {Roux, J.} and {Aguilar, J. A.} and {Bernabeu-Verdú, J.} and {Gómez, J. P.} and {Hernández-Rey, J. J.} and {Mangano, S.} and {Real, D.} and {Salesa, F.} and {Toscano, S.} and {Urbano, F.} and {Zornoza, J. D.} and {Nicolaou, C.} and {Razis, P.} and {Aharonian, F.} and {Delaney, S.} and {Drury, L.} and {Gabici, S.} and {Hooper, A.} and {Malishev, D.} and {Taylor, A.} and {Anton, G.} and {Auer, R.} and {Eberl, T.} and {Enzenhöfer, A.} and {Fehr, F.} and {Folger, F.} and {Fritsch, U.} and {Geyer, K.} and {Graf, K.} and {Herold, B.} and {Hößl, J.} and {Kadler, M.} and {Kalekin, O.} and {Kappes, A.} and {Katz, U. F.} and {Klein, R.} and {Kopper, C.} and {Kreykenbohm, I.} and {Kuch, S.} and {Lahmann, R.} and {Motz, H.} and {Neff, M.} and {Richardt, C.} and {Richter, R.} and {Roensch, K.} and {Schöck, F.} and {Seitz, T.} and {Shanidze, R.} and {Spies, A.} and {Wagner, S.} and {Wilms, J.} and {Albert, A.} and {Cohen, F.} and {Racca, C.} and {Stubert-Drouhin, D.} and {Alexandri, M.} and {Chronis, G.} and {Kontoyiannis, H.} and {Lykousis, V.} and {Stavrakakis, S.} and {Bourlis, G.} and {Christopoulou, P. E.} and {Gialas, I.} and {Gizani, N.} and {Leisos, A.} and {Papageorgiou, C.} and {Tsirigotis, A.} and {Tzamarias, S.} and {Barbarito, E.} and {Ceres, A.} and {Circella, M.} and {Mongelli, M.} and {Romita, M.} and {Bazzotti, M.} and {Biagi, S.} and {Carminati, G.} and {Cecchini, S.} and {Chiarusi, T.} and {Giacomelli, G.} and {Margiotta, A.} and {Spurio, M.} and {Aiello, S.} and {Caponetto, L.} and {Grimaldi, A.} and {Leonora, E.} and {Lo Presti, D.} and {Randazzo, N.} and {Reito, S.} and {Russo, G. V.} and {Sciliberto, D.} and {Sipala, V.} and {Urso, S.} and {Anghinolfi, M.} and {Bersani, A.} and {Battaglieri, M.} and {Brunoldi, M.} and {Cereseto, R.} and {DeVita, R.} and {Costantini, H.} and {Fratini, K.} and {Minutoli, S.} and {Musico, P.} and {Osipenko, M.} and {Piombo, D.} and {Ricco, G.} and {Ripani, M.} and {Taiuti, M.} and {Torazza, D.} and {Amore, I.} and {Cacopardo, G.} and {Cocimano, R.} and {Coniglione, R.} and {Costa, M.} and {D'Amico, A.} and {Distefano, C.} and {Giordano, V.} and {Imbesi, M.} and {Lattuada, D.} and {Migneco, E.} and {Musumeci, M.} and {Orlando, A.} and {Papaleo, R.} and {Pappalardo, V.} and {Piattelli, P.} and {Raia, G.} and {Riccobene, G.} and {Rovelli, A.} and {Sapienza, P.} and {Sedita, M.} and {Trovato, A.} and {Viola, S.} and {Habel, R.} and {Martini, A.} and {Trasatti, L.} and {Barbarino, G.} and {De Rosa, G.} and {Russo, S.} and {Castorina, E.} and {Flaminio, V.} and {Garaguso, R.} and {Grasso, D.} and {Marinelli, A.} and {Morganti, M.} and {Sollima, C.} and {Ameli, F.} and {Bonori, M.} and {Capone, A.} and {De Bonis, G.} and {Lucarelli, F.} and {Masullo, R.} and {Simeone, F.} and {Vecchi, M.} and {Bigourdan, B.} and {Bouquet, P.} and {Choqueuse, D.} and {Damy, G.} and {Drogou, J.} and {Guédé, Z.} and {Marvaldi, J.} and {Rolin, J.} and {Valdy, P.} and {Etiope, G.} and {Favali, P.} and {La Fratta, C.} and {Marinaro, G.} and {Guillard, G.} and {Pradier, T.} and {Felea, D.} and {Maris, O.} and {Pavalas, G.} and {Popa, V.} and {Radu, A.} and {Rujoiu, M.} and {Tonoiu, D.} and {Bellou, N.} and {Colijn, F.} and {Koske, P.} and {Staller, T.} and {Kalantar-Nayestanaki, N.} and {Kavatsyuk, O.} and {Löhner, H.} and {Bradbury, S.} and {Rose, J.} and {White, R. J.} and {Jouvenot, F.} and {Touramanis, C.} and {Lenis, D.} and {Marcoulaki, E. C.} and {Markou, C.} and {Papazoglou, I. A.} and {Rapidis, P. A.} and {Siotis, I.} and {Tzamariudaki, E.} and {Assis Jesus, A.} and {Berbee, E.} and {Berkien, A.} and {de Boer, R.} and {Boer Rookhuizen, H.} and {Bouwhuis, M.} and {Chen, C.} and {Decowski, P.} and {Gajanana, D.} and {Heijboer, A.} and {Heine, E.} and {van der Hoek, M.} and {Hogenbirk, J.} and {Jansweijer, P.} and {de Jong, M.} and {Kok, H.} and {Korporaal, A.} and {Mos, S.} and {Mul, G.} and {Palioselitis, D.} and {Peek, H.} and {Presani, E.} and {Reed, C.} and {Samtleben, D.} and {Schmelling, J.-W.} and {Steijger, J.} and {Timmer, P.} and {Werneke, P.} and {Wijnker, G.} and {Bakker, R.} and {Groenewegen, R.} and {van Haren, H.} and {Hillebrand, T.} and {van Heerwaarden, J.} and {Laan, M.} and {Smit, M.} and {Athanasopoulos, T.} and {Ball, A.} and {Belias, A.} and {Fotiou, A.} and {Kiskiras, Y.} and {Kostoglou, A.} and {Koutsoukos, S.} and {Maniatis, M.} and {Markopoulos, E.} and {Psallidas, A.} and {Stavropoulos, G.} and {Tsagli, V.} and {Vermisoglou, G.} and {Zhukov, V.} and {Perkin, J.} and {Thompson, L.} and {Gasparoni, F.} and {Bruni, F.} and {Kendziorra, E.} and {Santangelo, A.} and {Kooijman, P.} and {Bigongiari, C.} and {Emanuele, U.} and {Yepes, H.} and {Zúñiga, J.} and {Alba, J.} and {Ardid, M.} and {Bou-Cabo, M.} and {Camarena, F.} and {Espinosa, V.} and {Larosa, G.} and {Martínez-Mora, J.} and {Ramis, J.} and {Redondo, J.} and {Sánchez-Morcillo, V.} and {Maurin, G. and Monmarthe, E. and Moscoso, L. and Naumann, Ch. and Schuller, J.-P. and} and {Mangano, S. and Real, D. and Salesa, F. and Toscano, S. and Urbano, F. and Zornoza, J. D. and} and {Nicolaou, C. and Razis, P. and} and {Aharonian, F. and Delaney, S. and Drury, L. and Gabici, S. and Hooper, A. and Malishev, D. and} and {Taylor, A. and} and {Anton, G. and Auer, R. and Eberl, T. and Enzenh\{{\textbackslash}"o\}fer, A. and Fehr, F. and Folger, F. and} and {Fritsch, U. and Geyer, K. and Graf, K. and Herold, B. and H\{{\textbackslash}"o\}\{{\textbackslash}ss\}l, J. and Kadler, M. and} and {Kalekin, O. and Kappes, A. and Katz, U. F. and Klein, R. and Kopper, C. and Kreykenbohm, I. and} and {Kuch, S. and Lahmann, R. and Motz, H. and Neff, M. and Richardt, C. and Richter, R. and} and {Roensch, K. and Sch\{{\textbackslash}"o\}ck, F. and Seitz, T. and Shanidze, R. and Spies, A. and Wagner, S. and} and {Wilms, J. and} and {Albert, A. and Cohen, F. and Racca, C. and Stubert-Drouhin, D. and} and {Alexandri, M. and Chronis, G. and Kontoyiannis, H. and Lykousis, V. and Stavrakakis, S. and} and {Bourlis, G. and Christopoulou, P. E. and Gialas, I. and Gizani, N. and Leisos, A. and} and {Papageorgiou, C. and Tsirigotis, A. and Tzamarias, S. and} and {Barbarito, E. and Ceres, A. and Circella, M. and Mongelli, M. and Romita, M. and} and {Bazzotti, M. and Biagi, S. and Carminati, G. and Cecchini, S. and Chiarusi, T. and} and {Giacomelli, G. and Margiotta, A. and Spurio, M. and} and {Aiello, S. and Caponetto, L. and Grimaldi, A. and Leonora, E. and Lo Presti, D. and} and {Randazzo, N. and Reito, S. and Russo, G. V. and Sciliberto, D. and Sipala, V. and Urso, S. and} and {Anghinolfi, M. and Bersani, A. and Battaglieri, M. and Brunoldi, M. and Cereseto, R. and} and {DeVita, R. and Costantini, H. and Fratini, K. and Minutoli, S. and Musico, P. and} and {Osipenko, M. and Piombo, D. and Ricco, G. and Ripani, M. and Taiuti, M. and Torazza, D. and} and {Amore, I. and Cacopardo, G. and Cocimano, R. and Coniglione, R. and Costa, M. and} and {D'Amico, A. and Distefano, C. and Giordano, V. and Imbesi, M. and Lattuada, D. and} and {Migneco, E. and Musumeci, M. and Orlando, A. and Papaleo, R. and Pappalardo, V. and} and {Piattelli, P. and Raia, G. and Riccobene, G. and Rovelli, A. and Sapienza, P. and} and {Sedita, M. and Trovato, A. and Viola, S. and} and {Habel, R. and Martini, A. and Trasatti, L. and} and {Barbarino, G. and De Rosa, G. and Russo, S. and} and {Castorina, E. and Flaminio, V. and Garaguso, R. and Grasso, D. and Marinelli, A. and} and {Morganti, M. and Sollima, C. and} and {Ameli, F. and Bonori, M. and Capone, A. and De Bonis, G. and Lucarelli, F. and Masullo, R. and} and {Simeone, F. and Vecchi, M. and} and {Bigourdan, B. and Bouquet, P. and Choqueuse, D. and Damy, G. and Drogou, J. and Gu\{{\textbackslash}'e\}d\{{\textbackslash}'e\}, Z. and} and {Marvaldi, J. and Rolin, J. and Valdy, P. and} and {Etiope, G. and Favali, P. and La Fratta, C. and Marinaro, G. and} and {Guillard, G. and Pradier, T. and} and {Felea, D. and Maris, O. and Pavalas, G. and Popa, V. and Radu, A. and Rujoiu, M. and} and {Tonoiu, D. and} and {Bellou, N. and Colijn, F. and Koske, P. and Staller, T. and} and {Kalantar-Nayestanaki, N. and Kavatsyuk, O. and L\{{\textbackslash}"o\}hner, H. and} and {Bradbury, S. and Rose, J. and White, R. J. and} and {Jouvenot, F. and Touramanis, C. and} and {Lenis, D. and Marcoulaki, E. C. and Markou, C. and Papazoglou, I. A. and Rapidis, P. A. and} and {Siotis, I. and Tzamariudaki, E. and} and {Assis Jesus, A. and Berbee, E. and Berkien, A. and de Boer, R. and Boer Rookhuizen, H. and} and {Bouwhuis, M. and Chen, C. and Decowski, P. and Gajanana, D. and Heijboer, A. and Heine, E. and} and {van der Hoek, M. and Hogenbirk, J. and Jansweijer, P. and de Jong, M. and Kok, H. and} and {Korporaal, A. and Mos, S. and Mul, G. and Palioselitis, D. and Peek, H. and Presani, E. and} and {Reed, C. and Samtleben, D. and Schmelling, J.-W. and Steijger, J. and Timmer, P. and} and {Werneke, P. and Wijnker, G. and} and {Bakker, R. and Groenewegen, R. and van Haren, H. and Hillebrand, T. and van Heerwaarden, J. and} and {Laan, M. and Smit, M. and} and {Athanasopoulos, T. and Ball, A. and Belias, A. and Fotiou, A. and Kiskiras, Y. and} and {Kostoglou, A. and Koutsoukos, S. and Maniatis, M. and Markopoulos, E. and Psallidas, A. and} and {Stavropoulos, G. and Tsagli, V. and Vermisoglou, G. and Zhukov, V. and} and {Perkin, J. and Thompson, L. and} and {Gasparoni, F. and Bruni, F. and} and {Kendziorra, E. and Santangelo, A. and} and {Kooijman, P. and} and {Bigongiari, C. and Emanuele, U. and Yepes, H. and Z\{{\textbackslash}'u\}\{{\textbackslash}{\textasciitilde}n\}iga, J. and} and {Alba, J. and Ardid, M. and Bou-Cabo, M. and Camarena, F. and Espinosa, V. and Larosa, G. and} and {Mart\{{\textbackslash}'{\textbackslash}i\}nez-Mora, J. and Ramis, J. and Redondo, J. and S\{{\textbackslash}'a\}nchez-Morcillo, V.}},
	year = {2010},
}

@inproceedings{viola_acoustic_2016,
	title = {Acoustic positioning system for {KM3NeT}},
	volume = {236},
	doi = {10.22323/1.236.1169},
	booktitle = {Proceedings of {The} 34th {International} {Cosmic} {Ray} {Conference} —{PoS}({ICRC2015})},
	author = {Viola, Salvatore and Ardid, Miguel and Bertin, Vincent and LAHMANN, Robert and Pellegrino, Carmelo and Riccobene, Giorgio and Saldaña, Michel and Sapienza, Piera and Simeone, Francesco},
	month = aug,
	year = {2016},
	pages = {1169},
}

@phdthesis{lahmann_ultra-high-energy_2011,
	address = {Erlangen-Nürnberg},
	type = {Habilitation {Thesis}},
	title = {Ultra-{High}-{Energy} {Neutrinos} and {Their} {Acoustic} {Detection} in the {Sea}},
	url = {https://ecap.nat.fau.de/wp-content/uploads/2017/04/habil_schrift.pdf},
	language = {en},
	urldate = {2026-06-23},
	school = {Friedrich-Alexander Universität},
	author = {Lahmann, Robert},
	month = aug,
	year = {2011},
}

@article{fofonoff_n_algorithms_1983,
	title = {Algorithms for {Computation} of {Fundamental} {Properties} of {Seawater}},
	volume = {44},
	url = {https://www.researchgate.net/publication/33549403_Algorithms_for_Computation_of_Fundamental_Properties_of_Seawater},
	language = {en},
	journal = {UNESCO technical papers in marine science},
	author = {Fofonoff N., Millard R.},
	month = jan,
	year = {1983},
}

@article{wong_speed_1995,
	title = {Speed of sound in seawater as a function of salinity, temperature, and pressure},
	volume = {97},
	issn = {0001-4966},
	url = {https://doi.org/10.1121/1.413048},
	doi = {10.1121/1.413048},
	number = {3},
	urldate = {2026-06-23},
	journal = {The Journal of the Acoustical Society of America},
	author = {Wong, George S. K. and Zhu, Shi‐ming},
	month = mar,
	year = {1995},
	pages = {1732--1736},
}

@misc{valeport_limited_minisvs_2024,
	title = {{miniSVS} - {Sound} {Velocity} {Sensor} - {Datasheet}},
	url = {https://www.valeport.co.uk/content/uploads/2022/06/Valeport-miniSVS-Datasheet-1.pdf},
	language = {en},
	urldate = {2026-06-23},
	author = {Valeport Limited},
	month = feb,
	year = {2024},
}

@article{chen_speed_1977,
	title = {Speed of sound in seawater at high pressures},
	volume = {62},
	issn = {0001-4966, 1520-8524},
	url = {https://pubs.aip.org/jasa/article/62/5/1129/751179/Speed-of-sound-in-seawater-at-high-pressures},
	doi = {10.1121/1.381646},
	language = {en},
	number = {5},
	urldate = {2026-06-23},
	journal = {The Journal of the Acoustical Society of America},
	author = {Chen, Chen-Tung and Millero, Frank J.},
	month = nov,
	year = {1977},
	pages = {1129--1135},
}

@article{leroy_depth-pressure_1998,
	title = {Depth-pressure relationships in the oceans and seas},
	volume = {103},
	issn = {0001-4966, 1520-8524},
	url = {https://pubs.aip.org/jasa/article/103/3/1346/557949/Depth-pressure-relationships-in-the-oceans-and},
	doi = {10.1121/1.421275},
	language = {en},
	number = {3},
	urldate = {2026-06-23},
	journal = {The Journal of the Acoustical Society of America},
	author = {Leroy, Claude C. and Parthiot, François},
	month = mar,
	year = {1998},
	pages = {1346--1352},
}

@misc{sea-bird_electronics_inc_determination_nodate,
	title = {Determination of {Sound} {Velocity} {Sound} {Velocity} from {CTD} {Data}},
	url = {https://misclab.umeoce.maine.edu/ftp/instruments/CTD%2019+/seabird%20website%20disc%20Dec%202016/website/application_notes/AN06.htm},
	language = {en},
	urldate = {2026-06-23},
	author = {Sea-Bird Electronics inc.},
}

@article{aiello_first_2023,
	title = {First observation of the cosmic ray shadow of the {Moon} and the {Sun} with {KM3NeT}/{ORCA}},
	volume = {83},
	issn = {1434-6052},
	url = {https://doi.org/10.1140/epjc/s10052-023-11401-5},
	doi = {10.1140/epjc/s10052-023-11401-5},
	language = {en},
	number = {4},
	urldate = {2026-06-19},
	journal = {The European Physical Journal C},
	author = {Aiello, S. and Albert, A. and Alves Garre, S. and Aly, Z. and Ambrosone, A. and Ameli, F. and Andre, M. and Anghinolfi, M. and Anguita, M. and Ardid, M. and Ardid, S. and Aublin, J. and Bagatelas, C. and Bailly-Salins, L. and Baret, B. and Pree, S. Basegmez du and Becherini, Y. and Bendahman, M. and Benfenati, F. and Berbee, E. and Bertin, V. and Biagi, S. and Boettcher, M. and Cabo, M. Bou and Boumaaza, J. and Bouta, M. and Bouwhuis, M. and Bozza, C. and Brânzaş, H. and Bruijn, R. and Brunner, J. and Bruno, R. and Buis, E. and Buompane, R. and Busto, J. and Caiffi, B. and Calvo, D. and Campion, S. and Capone, A. and Carenini, F. and Carretero, V. and Castaldi, P. and Celli, S. and Cerisy, L. and Chabab, M. and Chau, N. and Chen, A. and Moursli, R. Cherkaoui El and Cherubini, S. and Chiarella, V. and Chiarusi, T. and Circella, M. and Cocimano, R. and Coelho, J. A. B. and Coleiro, A. and Coniglione, R. and Coyle, P. and Creusot, A. and Cruz, A. and Cuttone, G. and Dallier, R. and Darras, Y. and De Benedittis, A. and De Martino, B. and Burgo, R. Del and Palma, I. Di and Dìaz, A. F. and Diego-Tortosa, D. and Distefano, C. and Domi, A. and Donzaud, C. and Dornic, D. and Dörr, M. and Drakopoulou, E. and Drouhin, D. and Eberl, T. and Eddyamoui, A. and Eeden, T. van and Eff, M. and Eijk, D. van and Bojaddaini, I. El and Hedri, S. El and Enzenhöfer, A. and Espinosa, V. and Ferrara, G. and Filipović, M. D. and Filippini, F. and Fusco, L. A. and Gabriel, J. and Gal, T. and Méndez, J. García and Soto, A. Garcia and Garufi, F. and Oliver, C. Gatius and Geißelbrecht, N. and Gialanella, L. and Giorgio, E. and Girardi, A. and Goos, I. and Gozzini, S. R. and Gracia, R. and Graf, K. and Guderian, D. and Guidi, C. and Guillon, B. and Gutiérrez, M. and Haegel, L. and Haren, H. van and Heijboer, A. and Hekalo, A. and Hennig, L. and Hernández-Rey, J. J. and Huang, F. and Ibnsalih, W. Idrissi and Illuminati, G. and James, C. W. and Janezashvili, D. and de Jong, M. and de Jong, P. and Jung, B. J. and Kalaczyński, P. and Kalekin, O. and Katz, U. F. and Chowdhury, N. R. Khan and Kistauri, G. and Knaap, F. van der and Kooijman, P. and Kouchner, A. and Kulikovskiy, V. and Labalme, M. and Lahmann, R. and Lakhal, A. and Lamoureux, M. and Larosa, G. and Lastoria, C. and Lazo, A. and Breton, R. Le and Stum, S. Le and Lehaut, G. and Leonora, E. and Lessing, N. and Levi, G. and Liang, S. and Clark, M. Lindsey and Longhitano, F. and Maderer, L. and Majumdar, J. and Mańczak, J. and Margiotta, A. and Marinelli, A. and Markou, C. and Martin, L. and Martínez-Mora, J. A. and Martini, A. and Marzaioli, F. and Mastrodicasa, M. and Mastroianni, S. and Melis, K. W. and Miccichè, S. and Miele, G. and Migliozzi, P. and Migneco, E. and Mijakowski, P. and Mollo, C. M. and Morales-Gallegos, L. and Morley-Wong, C. and Moussa, A. and Muller, R. and Musone, M. R. and Musumeci, M. and Nauta, L. and Navas, S. and Nicolau, C. A. and Nkosi, B. and Fearraigh, B. Ó. and Orlando, A. and Oukacha, E. and González, J. Palacios and Papalashvili, G. and Papaleo, R. and Pastor Gomez, E. J. and Păun, A. M. and Păvălaş, G. E. and Pellegrino, C. and Peña Martínez, S. and Perrin-Terrin, M. and Perronnel, J. and Pestel, V. and Piattelli, P. and Pisanti, O. and Poirè, C. and Popa, V. and Pradier, T. and Pulvirenti, S. and Quéméner, G. and Rahaman, U. and Randazzo, N. and Razzaque, S. and Rea, I. C. and Real, D. and Reck, S. and Riccobene, G. and Robinson, J. and Romanov, A. and Greus, F. Salesa and Samtleben, D. F. E. and Losa, A. Sánchez and Sanguineti, M. and Santonastaso, C. and Santonocito, D. and Sapienza, P. and Sathe, A. and Schnabel, J. and Schneider, M. F. and Schumann, J. and Schutte, H. M. and Seneca, J. and Sgura, I. and Shanidze, R. and Sharma, A. and Simonelli, A. and Sinopoulou, A. and Smirnov, M. V. and Spisso, B. and Spurio, M. and Stavropoulos, D. and Stellacci, S. M. and Taiuti, M. and Tavzarashvili, K. and Tayalati, Y. and Tedjditi, H. and Thiersen, H. and Tsagkli, S. and Tsourapis, V. and Tzamariudaki, E. and Elewyck, V. Van and Vannoye, G. and Vasileiadis, G. and Versari, F. and Viola, S. and Vivolo, D. and Warnhofer, H. and Wilms, J. and de Wolf, E. and Yepes-Ramirez, H. and Yousfi, T. and Zavatarelli, S. and Zegarelli, A. and Zito, D. and Zornoza, J. D. and Zúñiga, J. and Zywucka, N.},
	month = apr,
	year = {2023},
	pages = {344},
}

@article{aiello_deep-sea_2020,
	title = {Deep-sea deployment of the {KM3NeT} neutrino telescope detection units by self-unrolling},
	volume = {15},
	copyright = {http://iopscience.iop.org/info/page/text-and-data-mining},
	issn = {1748-0221},
	url = {https://iopscience.iop.org/article/10.1088/1748-0221/15/11/P11027},
	doi = {10.1088/1748-0221/15/11/P11027},
	language = {en},
	number = {11},
	urldate = {2026-04-09},
	journal = {Journal of Instrumentation},
	author = {Aiello, S. and Albert, A. and Garre, S. Alves and Aly, Z. and Ameli, F. and Anassontzis, E.G. and Andre, M. and Androulakis, G. and Anghinolfi, M. and Anguita, M. and Anton, G. and Ardid, M. and Aublin, J. and Bagatelas, C. and Bakker, R. and Barbarino, G. and Baret, B. and Pree, S. Basegmez Du and Bendahman, M. and Berbee, E. and Berg, A.M. Van Den and Bertin, V. and Biagi, S. and Billault, M. and Bissinger, M. and Boettcher, M. and Boumaaza, J. and Bouta, M. and Bouwhuis, M. and Bozza, C. and Brânzaş, H. and Bruijn, R. and Brunner, J. and Buis, E. and Buompane, R. and Busto, J. and Cacopardo, G. and Caiffi, B. and Caillat, L. and Calvo, D. and Capone, A. and Carretero, V. and Castaldi, P. and Celli, S. and Chabab, M. and Chau, N. and Chen, A. and Cherubini, S. and Chiarella, V. and Chiarusi, T. and Circella, M. and Cocimano, R. and Coelho, J.A.B. and Coleiro, A. and Molla, M. Colomer and Colonges, S. and Coniglione, R. and Corredoira, I. and Cosquer, A. and Coyle, P. and Creusot, A. and Cuttone, G. and D'Amato, C. and D'Onofrio, A. and Dallier, R. and Palma, M. De and Palma, I. Di and Díaz, A.F. and Diego-Tortosa, D. and Distefano, C. and Domi, A. and Donà, R. and Donzaud, C. and Dornic, D. and Dörr, M. and Drouhin, D. and Eberl, T. and Eddyamoui, A. and Eeden, T. Van and Eijk, D. Van and Bojaddaini, I. El and Elsaesser, D. and Enzenhöfer, A. and Espinosa, V. and Fermani, P. and Ferrara, G. and Filipović, M.D. and Filippini, F. and Fusco, L.A. and Gabella, O. and Gal, T. and Soto, A. Garcia and Garufi, F. and Gatelet, Y. and Geisselbrecht, N. and Gialanella, L. and Giorgio, E. and Gostiaux, L. and Gozzini, S.R. and Gracia, R. and Graf, K. and Grasso, D. and Grella, G. and Grmek, A. and Guderian, D. and Guidi, C. and Hallmann, S. and Hamdaoui, H. and Haren, H. Van and Heerwaarden, J. Van and Heijboer, A. and Hekalo, A. and Henry, S. and Hernández-Rey, J.J. and Hillebrand, T. and Hofestädt, J. and Huang, F. and Ibnsalih, W. Idrissi and Ilioni, A. and Illuminati, G. and James, C.W. and De Jong, M. and De Jong, P. and Jung, B.J. and Kadler, M. and Kalaczyński, P. and Kalekin, O. and Katz, U.F. and Chowdhury, N.R. Khan and Kistauri, G. and Knaap, F. Van Der and Koffeman, E.N. and Kooijman, P. and Kouchner, A. and Kreter, M. and Kulikovskiy, V. and Laan, M. and Lahmann, R. and Lamare, P. and Larosa, G. and Laurence, J. and Breton, R. Le and Leonardi, O. and Leone, F. and Leonora, E. and Levi, G. and Lincetto, M. and Clark, M. Lindsey and Lipreau, T. and Longhitano, F. and Lopez-Coto, D. and Maderer, L. and Mańczak, J. and Mannheim, K. and Margiotta, A. and Marinelli, A. and Markou, C. and Martin, L. and Martínez-Mora, J.A. and Martini, A. and Marzaioli, F. and Mastroianni, S. and Mazzou, S. and Melis, K.W. and Miele, G. and Migliozzi, P. and Migneco, E. and Mijakowski, P. and Miranda, L.S. and Mollo, C.M. and Mongelli, M. and Morganti, M. and Moser, M. and Moussa, A. and Muller, R. and Pérez, D. Muñoz and Musumeci, M. and Nauta, L. and Navas, S. and Nicolau, C.A. and Fearraigh, B. Ó and O'Sullivan, M. and Organokov, M. and Orlando, A. and González, J. Palacios and Papalashvili, G. and Papaleo, R. and Pastore, C. and Păun, A.M. and Păvălaş, G.E. and Pellegrino, C. and Perrin-Terrin, M. and Piattelli, P. and Pieterse, C. and Pikounis, K. and Pisanti, O. and Poirè, C. and Popa, V. and Pradier, T. and Pühlhofer, G. and Pulvirenti, S. and Rabyang, O. and Raffaelli, F. and Randazzo, N. and Razzaque, S. and Real, D. and Reck, S. and Riccobene, G. and Richer, M. and Rivoire, S. and Rovelli, A. and Greus, F. Salesa and Samtleben, D.F.E. and Losa, A. Sánchez and Sanguineti, M. and Santangelo, A. and Santonocito, D. and Sapienza, P. and Schnabel, J. and Schumann, J. and Seneca, J. and Sgura, I. and Shanidze, R. and Sharma, A. and Simeone, F. and Sinopoulou, A. and Spisso, B. and Spurio, M. and Stavropoulos, D. and Steijger, J. and Stellacci, S.M. and Taiuti, M. and Tayalati, Y. and Tenllado, E. and Tézier, D. and Thakore, T. and Tingay, S. and Tzamariudaki, E. and Tzanetatos, D. and Elewyck, V. Van and Vasileiadis, G. and Versari, F. and Viola, S. and Vivolo, D. and De Wasseige, G. and Wilms, J. and Wojaczyński, R. and De Wolf, E. and Zavatarelli, S. and Zegarelli, A. and Zito, D. and Zornoza, J.D. and Zúñiga, J. and Zywucka, N.},
	month = nov,
	year = {2020},
	pages = {P11027--P11027},
}

@article{aiello_km3net_2022,
	title = {The {KM3NeT} multi-{PMT} optical module},
	volume = {17},
	issn = {1748-0221},
	url = {https://iopscience.iop.org/article/10.1088/1748-0221/17/07/P07038},
	doi = {10.1088/1748-0221/17/07/P07038},
	language = {en},
	number = {07},
	urldate = {2026-04-09},
	journal = {Journal of Instrumentation},
	author = {Aiello, S. and Albert, A. and Alshamsi, M. and Alves Garre, S. and Aly, Z. and Ambrosone, A. and Ameli, F. and Andre, M. and Androulakis, G. and Anghinolfi, M. and Anguita, M. and Ardid, M. and Ardid, S. and Aublin, J. and Avgitas, T. and Bagatelas, C. and Bailly-Salins, L. and Baret, B. and Basegmez Du Pree, S. and Bendahman, M. and Benfenati, F. and Berbee, E. and Van Den Berg, A.M. and Bertin, V. and Van Beveren, V. and Biagi, S. and De Boer, R. and Boettcher, M. and Bou Cabo, M. and Boumaaza, J. and Bouta, M. and Bouwhuis, M. and Bozza, C. and Brânzaş, H. and Bruijn, R. and Brunner, J. and Bruno, R. and Buis, E. and Buompane, R. and Busto, J. and Cacopardo, G. and Caiffi, B. and Calvo, D. and Campion, S. and Capone, A. and Carretero, V. and Castaldi, P. and Celli, S. and Chabab, M. and Champion, C. and Chau, N. and Chen, A. and Cherubini, S. and Chiarella, V. and Chiarusi, T. and Circella, M. and Cocimano, R. and Coelho, J.A.B. and Coleiro, A. and Colomer Molla, M. and Coniglione, R. and Coyle, P. and Creusot, A. and Cruz, A. and Cuttone, G. and D'Amato, C. and D'Amico, A. and Dallier, R. and De Benedittis, A. and De Martino, B. and De Wasseige, G. and Di Palma, I. and Díaz, A.F. and Diego-Tortosa, D. and Distefano, C. and Domi, A. and Donzaud, C. and Dornic, D. and Dörr, M. and Drakopoulou, E. and Drouhin, D. and Eberl, T. and Eddyamoui, A. and Van Eeden, T. and Van Eijk, D. and El Bojaddaini, I. and El Hedri, S. and Enzenhöfer, A. and Espinosa, V. and Fermani, P. and Ferrara, G. and Filipović, M.D. and Filippini, F. and Fransen, J. and Fusco, L.A. and Gajanana, D. and Gal, T. and García Méndez, J. and García Soto, A. and Garufi, F. and Gatelet, Y. and Gatius Oliver, C. and Geißelbrecht, N. and Gialanella, L. and Giorgio, E. and Gozzini, S.R. and Gracia, R. and Graf, K. and Grella, G. and Grmek, A. and Gromov, I. and Guderian, D. and Guidi, C. and Guillon, B. and Gutiérrez, M. and Häfner, J. and Haegel, L. and Hallmann, S. and Hamdaoui, H. and Van Haren, H. and Heijboer, A. and Hekalo, A. and Hennig, L. and Hernández-Rey, J.J. and Hofestädt, J. and Huang, F. and Idrissi Ibnsalih, W. and Ilioni, A. and Illuminati, G. and James, C.W. and Janezashvili, D. and Jansweijer, P. and De Jong, M. and De Jong, P. and Jung, B.J. and Kalaczyński, P. and Kalekin, O. and Katz, U.F. and Kayzel, F. and Khan Chowdhury, N.R. and Kistauri, G. and Van Der Knaap, F. and Kooijman, P. and Koopstra, J. and Kouchner, A. and Kulikovskiy, V. and Labalme, M. and Lahmann, R. and Lamoureux, M. and Larosa, G. and Lastoria, C. and Lazo, A. and Le Breton, R. and Le Stum, S. and Lehaut, G. and Leonardi, O. and Leone, F. and Leonora, E. and Lessing, N. and Levi, G. and Lincetto, M. and Lindsey Clark, M. and LLorens Alvarez, C. and Longhitano, F. and Lopez-Coto, D. and Maderer, L. and Majumdar, J. and Mańczak, J. and Margiotta, A. and Marinelli, A. and Markou, C. and Martin, L. and Martínez-Mora, J.A. and Martini, A. and Marzaioli, F. and Mastroianni, S. and Melis, K.W. and Miele, G. and Migliozzi, P. and Migneco, E. and Mijakowski, P. and Miranda, L.S. and Mollo, C.M. and Mongelli, M. and Moussa, A. and Muller, R. and Musumeci, M. and Nauta, L. and Navas, S. and Nicolau, C.A. and Nkosi, B. and Ó Fearraigh, B. and O'Sullivan, M. and Organokov, M. and Orlando, A. and Palacios González, J. and Papalashvili, G. and Papaleo, R. and Passaro, Gianluca and Passaro, Giuseppe and Pastore, C. and Păun, A.M. and Păvălaş, G.E. and Pellegrini, G. and Pellegrino, C. and Perrin-Terrin, M. and Pestel, V. and Piattelli, P. and Pieterse, C. and Pisanti, O. and Poirè, C. and Popa, V. and Pradier, T. and Probst, I. and Pulvirenti, S. and Quéméner, G. and Randazzo, N. and Razzaque, S. and Real, D. and Reck, S. and Riccobene, G. and Rocco, R. and Romanov, A. and Rovelli, A. and Salesa Greus, F. and Samtleben, D.F.E. and Sánchez Losa, A. and Sanguineti, M. and Santonocito, D. and Sapienza, P. and Schmeitz, R. and Schmelling, J. and Schnabel, J. and Schneider, M.F. and Schumann, J. and Schutte, H.M. and Seneca, J. and Sgura, I. and Shanidze, R. and Sharma, A. and Sinopoulou, A. and Smirnov, M.V. and Spisso, B. and Spurio, M. and Stavropoulos, D. and Stellacci, S.M. and Taiuti, M. and Tatone, F. and Tayalati, Y. and Tedjditi, H. and Thiersen, H. and Timmer, P. and Tingay, S. and Tsagkli, S. and Tsourapis, V. and Tzamariudaki, E. and Tzanetatos, D. and Valieri, C. and Van Elewyck, V. and Vasileiadis, G. and Versari, F. and Viola, S. and Vivolo, D. and Wilms, J. and Wojaczyński, R. and De Wolf, E. and Yousfi, T. and Zavatarelli, S. and Zegarelli, A. and Zito, D. and Zornoza, J.D. and Zúñiga, J. and Zywucka, N.},
	month = jul,
	year = {2022},
	pages = {P07038},
}

\end{document}
\typeout{get arXiv to do 4 passes: Label(s) may have changed. Rerun}